# Analysis of human chorionic gonadotropin glycoforms by nano-liquid chromatography-mass spectrometry: novel strategies based on mobile phase additive and adduct dissociation

**Authors**

Pierre Besson-Magdelain[1], Christophe Chendo[1], Audrey Combès[1], Valérie Pichon[1,2], Nathalie Delaunay[1]

1 - Laboratory of Analytical, Bioanalytical Sciences and Miniaturization, Chemistry, Biology and Innovation (CBI) UMR 8231, ESPCI Paris PSL, CNRS, PSL Research University, Paris, France.

2 - Sorbonne Université, Paris, France.

**Corresponding author**

Nathalie Delaunay, UMR CBI 8231, ESPCI Paris PSL, 10 rue Vauquelin, 75231 Paris cedex 05, France. Tel: (+33)1 4079 4651. nathalie.delaunay@espci.fr. ORCID: 0000-0003-3008-0286.

# Abstract

The nano-LC-HRMS method previously developed for the analysis of human chorionic gonadotropin (hCG) glycoforms at the intact level involved trifluoroacetic acid (TFA) as ion-pairing agent in the LC mobile phase to favor separation, but resulted in both a significant decrease in the mass spectrometry (MS) signal and in complex mass spectra due to the presence of numerous adduct forms leading to a time-consuming manual data treatment and contributing to the MS signal decrease. To find the best balance between LC resolution, ESI ionization, and absence of adduct detection, two main strategies were here explored for the first time for hCG characterization. To enhance MS signal and reduce adduct formation, a decrease from 0.05% to 0.025% of TFA concentration was first assayed. It led to an efficient increase of MS signal intensities, but high glycoform/adduct ratios were still detected. The switch from TFA to difluoroacetic acid (DFA) 0.05% significantly improved the intensity of the signal in MS and significantly decreased adduct ratios (from 30 to 10%), despite some co-elution of hCG alpha (hCGα) and beta (hCGβ) glycoforms during LC separation. Keeping DFA as ion-pairing agent, the All Ion Fragmentation mode of the Orbitrap mass spectrometer efficiently dissociated the remaining adducts leading to an increase in MS signal intensity by a factor 3 to 11 for hCGα glycoforms and 6 to 23 for hCGβ glycoforms. With these conditions, 76 hCGα and 200 hCGβ glycoforms were detected, resulting in a significant increase in the number of glycoforms detected compared with the initial method: a twofold increase for hCGα and a sixfold increase for hCGβ, thereby enabling a more detailed characterization of hCG glycosylation.

# 1. Introduction

Human chorionic gonadotropin (hCG), better known as the pregnancy hormone, is composed of two non-covalently linked subunits, hCGα and hCGβ. hCGα contains 2 N-glycosylation sites on 2 asparagine residues, Asn-52 and Asn-78. hCGβ contains 2 N-glycosylation sites on Asn-13 and Asn-30 and 4 O-glycosylation sites on serine residues: Ser-121, Ser-127, Ser-132 and Ser-138 [1]. The presence of these 8 glycosylation sites leads to numerous hCG glycoforms, and it was demonstrated that certain abnormal hCG glycosylation patterns can be associated with pregnancy-related illness. For example, Trisomy 21 (Down syndrome) expresses a different glycosylation pathway compared to control [2,3]. It was also shown that hyperglycosylated hCGβ has an impact on breast cancer growth and metastasis [4]. Therefore, there is a need to characterize hCG glycosylation.

Glycoproteins can be characterized using three main analytical strategies. The first one and the most commonly used is the bottom-up approach. It involves an enzymatic digestion followed by glycopeptide analysis using liquid chromatography (LC) coupled to mass spectrometry (MS) [5-7]. The second one is the glycan release approach involving an enzymatic deglycosylation step followed by derivatization of the glycans prior to their analysis by capillary electrophoresis (CE) or LC often coupled with MS [7,8]. The third one consists in analyzing the intact glycoforms without any pre-treatment using CE or LC coupled to MS [9-11]. These three approaches are complementary and therefore all valuable. For example, only analysis at the level of intact molecules allows us to determine the structure and number of glycoforms.

Regarding hCG, several studies were carried out using at least one of the three analytical strategies mentioned above. The bottom-up approach was by far the most common one used for hCG [12-15], even if the one based on the released glycans was also used [15-17]. Regarding the analysis of hCG at the intact level to characterize its glycoforms, capillary zone electrophoresis with UV or MS detection [17,18] and LC-MS with RP or HILIC modes have been used [14,19-23]. Toll et al. were the first to analyze hCG by LC-MS and to observe two wide peaks using a trifluoroacetic acid (TFA)-based mobile phase, one for hCGα and one for hCGβ glycoforms [14]. Nevertheless, the lack of resolution of the used mass spectrometer (ion trap quadrupole) only allowed a tentative identification of the glycan present on a dozen glycoforms of each subunit. Our group proposed next a method involving reverse phase LC using FA as mobile phase additive coupled to high-resolution mass spectrometry (HRMS) using a TOF analyzer leading to the detection of about 30 hCGα glycoforms when analyzing Ovitrelle®, a recombinant hCG-based drug [20]. This method was subsequently implemented by Lebede et al., but this time using an Orbitrap as the analyzer and combining it with bottom-up and glycan analysis approaches [21]. Using also an Orbitrap, we switched from LC to nano-LC [22], to benefit from the nano-LC advantages [24]. Sensitivity was improved by a factor of 40, enabling not only the detection but also the identification of the 30 glycoforms of hCGα in Ovitrelle®. However, no hCGβ glycoforms were detected probably due to the larger number of glycans (6 for the beta subunit versus 2 for the alpha), which must interfere with the ionization step. Therefore, TFA was used as substitute of FA as ion-pairing agent to improve the separation, which effectively allowed the elution of the hCGα and hCGβ glycoforms into two resolved chromatographic massifs [23]. It resulted in an increase in the number of hCGα glycoforms detected from 30 to 42 analyzing Ovitrelle®. Most importantly, 33 hCGβ glycoforms were detected.

Unfortunately, it was observed that, while TFA allowed the separation of the hCGα and hCGβ glycoforms into two resolved chromatographic massifs, thereby improving the detection by HRMS of the hCGβ glycoforms, it also led to the formation of numerous adducts that a glycoform can form with one or several TFA molecules. This results in complex MS spectra that make data processing difficult and time-consuming, as it unfortunately has to be done manually. Moreover, numerous adducts spread the intensity of a given glycoform over several signals, lowering sensitivity. It was therefore necessary to improve again the nano-LC-HRMS method to further increase the number of glycoforms detected. To find the best balance between separation, ionization, and absence of adduct detection, two main strategies were explored. The first one aimed to reduce the mobile phase ion-pairing content or to change its nature, replacing TFA by difluoroacetic acid (DFA). In the literature, its tendency to be a suitable alternative to TFA has been demonstrated for the analysis in LC-MS of small molecules [25] but also for larger biomolecules at the intact level (monoclonal antibodies, human erythropoietin (EPO), interferon-beta-1a (IFN-β-1a), antibody-drug conjugate, and growth factors) [26-29]. The second strategy investigated was to use a dissociation mode of the mass spectrometer to break the adducts. For this, two modes were evaluated, the all-ion fragmentation (AIF) and the ion-source collision induced dissociation (isCID). Additionally, a data processing with multiple criteria such as limit of intensity for glycoform MS signal and quality of the glycoform isotopic cluster was developed and used throughout this study to detect as many hCG glycoforms as possible with high confidence, reducing possible missing information.

## 2. Experimental

### 2.1 Chemicals and reagents

HPLC-grade acetonitrile (ACN) and LC-MS-grade water were supplied by Carlo Erba (Val de Reuil, France). Trifluoroacetic acid (TFA) and difluoroacetic acid (DFA) were supplied by Sigma Aldrich (Saint-Quentin Fallavier, France). Ultra-pure water was obtained with a Milli-Q Purification system from Millipore (Molsheim, France). Ovitrelle® (Organon, Oss, The Netherlands) is a drug made of recombinant hCG from a Chinese hamster ovary cell line. Ovitrelle® contains 250 µg of hCG suspended in 500 µL of suspension liquid.

### 2.2 Sample preparation

The hCG drug stock solution was desalted and filtered to remove additives and excipients from the formulation with ultra-centrifugal units (Microcon, Merck, Darmstadt, Germany) with a molecular weight (MW) cut-off of 10 kDa during 10 min, 4°C at 10,000 rpm. After this step, the residues were washed with water and finally the samples were recovered from the inverted membrane by centrifugation for 2 min at 10,000 rpm and the volumes were adjusted with ultra-pure water to obtain a final concentration of 500 $µg.ml^{-1}$ of hCG.

## 2.3 Nano-LC-HRMS system

The analysis of hCG by nano-LC-HRMS was carried out using a nano-LC system (NC 3500 RS, ThermoFisher Scientific, Courtaboeuf, France) coupled to an Orbitrap mass spectrometer (Exactive plus, ThermoFisher Scientific). The precolumn was a C18 PepMap (0.3 x 5 mm i.d., 300 Å) packed with 5 µm particles (ThermoFisher Scientific) while the column was a Zorbax 300SB-C18 RSLC C18 (150 x 0.075 mm i.d., 300 Å) packed with 3.5 µm particles (Agilent Technologies, Les Ulis, France). The mobile phase was composed of (A) $H_2O$/ACN (98/2; v/v) and (B) $H_2O$/ACN (10/90; v/v) acidified with TFA at 0.05 or 0.025% v/v or DFA at 0.05 or 0.1% v/v or a mix of TFA and DFA at 0.025% each to obtained 0.05% v/v. The gradient starts at 10% of B, increasing the composition to 50% in 40 min, followed by a rapid increase to 90% in 5 min, a 5 min plateau and a return to 10% in 5 min followed by 10 min of equilibration step. The column temperature was set at 60°C. The injection volume and injection mode were 1 µL and partial loop mode, respectively. The flow-rate was set at 300 $nl.min^{-1}$. An emitter coupling the nano-LC system to the nanoESI source (EASY-spray source) of the mass spectrometer was added downstream the column. The EASY-spray source parameters were: capillary voltage, 2.7 kV; capillary temperature, 320°C; S-Lens, 60; sheath, auxiliary, and sweep gas flows at 0. The analyses were performed solely in positive ion mode, using full scan mode and, where indicated, AIF fragmentation with $N_2$ as the collision gas. The mass spectrometer was operated using a scan range from mass-to-charge (*m/z*) 1,000 to 4,000 with a scan rate of 1 spectrum/s. The mass resolution was set to 140,000 at *m/z* 200, the AGC target was 3e6, and the maximum injection time was 200 ms. For the isCID experiments, an EASY-Spray C18 column (Acclaim PepMap300, 150 mm i.d. x 0.075 mm, 300 Å) packed with 5 µm particles (ThermoFisher Scientific) was used. The same nanoLC parameters and conditions mentioned above were used. The EASY-spray source parameters were: capillary voltage, 1.7 kV; capillary temperature, 280°C; S-Lens, 60; sheath, auxiliary, and sweep gas flows at 0.

## 2.4 Nano-LC-HRMS data processing

In this study, two manual data processing procedures were developed and used. The first one is associated to the optimization of the analytical method. Due to the complexity of the MS data and the presence of several hundreds of different glycoforms, several glycoforms were selected as reference to evaluate for each nano-LC-HRMS condition tested the impact on the adduct formation and the MS signal intensity. For each glycoform of reference, the isotopic profile was zoomed on the three most intense charge states. The intensities of the three most intense isotopes were collected and summed to obtain the overall MS intensity of the studied glycoform.

The second data treatment aims to determine the number of detected glycoforms and their elemental composition thanks to accurate mass measurements. Due to the intact level analysis, only a general combination regrouping class of saccharides (hexose, hexose-N-acetylated, sialic acid…) was determined for a given glycoform without no precise saccharide identification (glucose, mannose, etc…). For that, each massif on the chromatographic profile was divided into several sections of different time ranges, between 10 s and 30 s, according to the TIC signal intensity of the considered time range. For example, close to the edge of the peak of interest where the signal intensity is low, the time range is large (*i.e.* 30 s) whereas when the signal intensity of the section of the chromatographic massif is high due to the co-elution of numerous glycoforms, the time range is reduced to 10 s to simplify as much as possible the resulting spectrum. For each section considered, the average mass spectrum was extracted and for each isotopic profile, the most intense peak was identified and the *m/z* value reported. This *m/z* value allowed the determination of the nature of the hCG subunit (alpha or beta) plus its potential saccharide composition.

## 3. Results and discussion

### 3.1 Limitations using the previously optimized nano-LC-HRMS method

A nano-LC-HRMS method based on a C18 silica column and a mobile phase containing 0.05% of TFA as ion pairing agent has been previously developed by our group [23]. The base peak chromatogram (BPC) obtained when analyzing hCG is reported in Figure 1A. Two well resolved massifs, one corresponding to hCGα glycoforms and the other to hCGβ glycoformes, appear. However, the resulting average mass spectrum provided in Figure 1B for seven times charged hCGα glycoform ions illustrates the complexity of the resulting MS data. Indeed, many ions that could correspond to at least several dozen different glycoforms were detected such as glycoforms adducted to TFA, with the number of TFA adducted to one glycoform varying from 1 to 3 (Figure 1C). Regarding the hCGβ glycoforms, the average mass spectrum presented Figure 1D highlights the drastically greater complexity of the MS signal obtained. To the best of our knowledge, there is no specialized software for identifying glycoforms. Therefore, the use of an automated data processing could lead to a very large overestimation of the number of glycoforms or wrong attributions. This is why, a manual data processing was done.

Thus, to save time, we proposed in this study to arbitrary select several hCGα glycoforms as reference glycoforms: four glycoforms so-called αG1 through αG4 giving among the most intense MS signals, as well as three medium-intense glycoforms (αG5 to αG7) and two low intense glycoforms (αG8 and αG9). Similarly, three intense hCGβ glycoforms (βG1 through βG3), one medium-intense hCGβ glycoforms (βG4) and two low intense hCGβ glycoforms (βG5 and βG6) were selected. Figures 1E and Figure 11F present the selected glycoforms and illustrate the need to select multiple reference glycoforms regarding the complexity of the MS data. It can be seen that their intensities can differ by more than two orders of magnitude. In addition, their theoretical monoisotopic masses are given in the first column of Table 1.

Figures 2 and 3 present the sum of the intensities of the 3 most intense MS peaks at 3 different charge states, z= +6 to +8 for TFA at 0.05% for hCGα and hCGβ reference glycoforms, respectively. The ratio between the MS intensity of each glycoform and its adduct forms (sum of the adducts with one, two, and three molecules of TFA) was calculated for the intense and medium-intense glycoforms with these initial analytical conditions using 0.05% of TFA (the intensities of the adduct forms were too low to detect them for the low intense hCGα and hCGβ glycoforms of reference). The proportion of adduct forms was between 17% and 44% for the hCGα glycoforms and 41% and 100% for the hCGβ. These high values have led us to review the analysis conditions in order to find a better compromise between chromatographic separation of glycoforms, electrospray ionization, and reduction of the proportion of adduct forms to enhance the MS signal of glycoforms while simplifying the manual processing of MS data. This would also allow the detection of additional glycoforms with low signal and/or low concentration.

## 3.2 Modification of the ion-pairing agent content and nature

Two different approaches were first considered: the diminution of the TFA content, which had not been tested in our previous study [23], or the use of DFA as ion-pairing agent. Indeed, it was reported in the literature that DFA can be an alternative to TFA for other biomolecules analysis to improve the electrospray ionization efficiency and MS sensitivity [26-29]. This is why it seemed interesting to investigate the potential of DFA for the analysis of hCG glycoforms. In both approaches, the main objective was to maintain good chromatographic resolution while maximizing the ionization of hCG glycoforms and minimizing the adduct form detection.

The first approach was to reduce the TFA content in the nano-LC mobile phase, from 0.05 to 0.025%. As expected, a decrease in the chromatographic resolution between the two massifs was observed but they remain separated at the baseline (Figures 4A and 4B). Regarding the MS signal that is reported in Figures 2 and 3 for hCGα and hCGβ reference glycoforms respectively, a gain of a factor of 2 to 5 was observed. It confirmed that, as expected, reducing ion-pairing agent content decreased the ion-suppression effect and thereby maximized the ionization of the hCG glycoforms. Nevertheless, the glycoform/adduct form ratios are still above 30% for all the hCG glycoforms of reference. This indicates that reducing the ion-pairing agent content without reducing the formation of TFA-adducts but. The complexity of the mass spectrum and the ion-suppression effect induced by the adduct form detection is still the major issue of the analytical method. This is why another strategy was considered.

The performance of DFA as ion-pairing agent was then investigated. To this end, DFA was introduced at the same concentration as TFA, *i.e.* 0.05%. The resulting base peak chromatogram presented in Figure 4C shows that retention and resolution were significantly reduced compared to those obtained with TFA, with two massifs partially co-eluted and lower retention times (21.4 and 24.0 min with TFA versus 19.8 and 21.5 min with DFA). This effect on retention time had already been reported and discussed [29]. In terms of resolution, DFA has a lower acidity than TFA and is less likely to form ion pairs, making it less effective than TFA at minimizing secondary interactions with the stationary phase. Regarding the MS peak intensities reported in Figures 2 and 3, DFA led to an increase in intensity by a factor of at least 2 and up to 5 for all the hCG glycoforms of reference, except for the hCGα glycoforms of low intensity compared to MS signal obtained with TFA at the same concentration. Moreover, the glycoform/adduct form ratios were reduced by a factor of at least 2. Additionally, some adduct forms of glycoforms were no longer detected with DFA at 0.05%, even for intense or medium-intense glycoforms such as for αG1, αG6, αG7, and βG3. The adducts may still be formed, but at a level below the detection limit of the analytical method.

As DFA at 0.05% induced a co-elution of the two chromatographic massifs, the content of DFA was increased to 0.1%. As it can be observed Figure 4D, the resolution between the two chromatographic massifs was improved, eliminating the co-elution. This enhancement may reduce the ion-suppression effect between co-eluted hCG glycoforms and thus increase the MS sensitivity. Nevertheless, Figures 2 and 3 show a drastic decrease in MS peaks intensity. For medium- and low-intensity glycoforms of reference, some are even no longer detected. In conclusion, whether using TFA or DFA, the same behavior was observed: a lower content of ion-pairing agent results in lower chromatographic resolution but higher MS peak intensity.

The major issue when using DFA is the partial co-elution of the two chromatographic massifs, whereas it was not the case with TFA. Therefore, the use of a mixture of DFA and TFA at 0.025% each (*i.e.* a total of 0.05%) was tested to obtain a better compromise between LC resolution and MS sensitivity. The resulting chromatogram is presented Figure 4E. Regarding the MS signals presented in Figures 2 and 3, for most of the reference glycoforms the intensities are quite similar using TFA 0.025% or the mixture DFA/TFA. Figure 5 presents the full average mass spectra corresponding to the first chromatographic peak massif using 0.05% of DFA (Figure 5A), 0.05% of TFA (Figure 5B) and DFA/TFA mixture, each at 0.025% (Figure 5C). The same charge state distribution is observed for the TFA and TFA/DFA mixture (*i.e.*, the three most intense charge distribution z=+6, z=+7, and z=+8) whereas it is different for DFA with the tested conditions (*i.e.*, the three most intense charge distribution z=+7, z=+8, and z=+9). A zoom of the MS spectra at charge state z=+8 corresponding to one glycoform and its first adduct form associated is presented using DFA 0.05% (Figure 5D), TFA 0.05% (Figure 5E) and DFA/TFA mixture each at 0.025% (Figure 5F). It can be clearly observed that the DFA adduct form (*m/z* 1802.3) is not detected using the DFA/TFA mixture whereas the TFA adduct form (*m/z* 1804.7) is clearly present. It should be noted that this phenomenon is the same whatever the glycoform and its adduct forms (data not shown). All those results reflect the fact that hCG glycoforms have more affinity for TFA than for DFA. Therefore, it seems a better compromise to select DFA alone as ion-pairing agent to limit the formation of adducted forms, even if some co-elution of the hCGα and hCGβ glycoforms occurs, which can disturb their ionization in electrospray. Thus, a percentage of 0.05% of DFA in mobile phase was retained as the best compromise for the characterization of hCG glycoforms. Table 1 presents the retention time and the peak intensity of each hCG glycoform of reference with this LC condition. It can be observed that good repeatability was obtained for both parameters, with retention time RSD values below 1% and peak intensity RSD values below 17% with an average close to 6% (n=3).

### 3.3 Potential of MS modes for adduct dissociation

The second method for limiting the impact of adducts, which cannot be avoided in the presence of additives necessary for the separation of glycoforms, is to attempt to dissociate them. For this, two dissociation techniques inherent to the Orbitrap mass spectrometer used were evaluated. However, it is important to bear in mind that high energy input could fragment the glycoforms along with the adducts, resulting in a loss of information. For both dissociation techniques, initial tests were performed using 0.05% TFA in the mobile phase to compare with the initial analytical conditions and confirm the affinity difference between TFA and DFA for glycoforms.

The first dissociation technique evaluated was the in-source Collision-Induced Dissociation (isCID). In this mode, an additional voltage is applied in the ionization source to accelerate the ions freshly formed to collide with the air at atmospheric pressure. Since the collision should cause ion dissociation, it was expected that it would dissociate the adduct forms before their detection, as it was the case for the dissociation adduct forms of intact glycoproteins (IFN-β-1a and EPO) [26]. The isCID voltage is limited to 100 V for the instrument used in this study, so this is the voltage value selected. It is worthwhile to notice that these isCID experiments were the only ones carried out with an EASY-spray source (just before the supplier stopped selling the Easyspray columns) and quite different voltage parameters, which may explain the difference in the charge distribution profiles between Figures 6A and 6B. Average mass spectra of the peak massif corresponding to the hCGα glycoforms obtained with 0.05% TFA without and with isCID dissociation are presented in Figures 6A and 6B, respectively. Figure 6C presents the comparison of the MS signals of the intense hCGα reference glycoforms with and without isCID at 100 V. The glycoform/adduct form ratios were around 30% in both cases. Therefore, the isCID mode was not efficient in our case to dissociate TFA from glycoforms and was no longer evaluated in this study.

The second dissociation method tested was the All Ion Fragmentation (AIF) mode, where all ions within the full *m/z* range are introduced into the collision cell of the Orbitrap and submitted to collision-induced dissociation. The resulting average mass spectra of the peak massif corresponding to the hCGα glycoforms with or without using AIF are presented on Figures 7A and 7B, respectively. First, a slight change between Figures 6A and 7A can be observed, which can be explained by the use of the Easyspray source and column for isCID experiments as previously mentioned. Nevertheless, Figures 7A and 7B can be directly compared, as they were obtained with the same analytical conditions, with the exception of the AIF implementation. The lowest energy value possible for the instrument (*i.e.,* 10 eV) was applied. It can be observed that there is no modification of the charge state distribution, which may indicate that glycoform dissociation is not observed in addition with a less complex MS spectrum. The comparison of MS signals with or without AIF, shown in the histogram (Figure 7C), highlights an impressive six-fold increase in the intensity of the MS signal for glycoforms. Furthermore, it should be noted that the ratio of adduct forms detected decreased from 30% without AIF to approximatively 3% with AIF. Thus, the use of the AIF mode at 10 eV allowed the dissociation of numerous adduct forms and, as a result, their elimination from the mass spectra. This MS mode was thus used for the remainder of the study.

Unfortunately, using TFA at 0.05% with AIF at 10 eV, some adduct forms were still detected by the analyzer. Therefore, the combination of the AIF mode with the use of DFA at 0.05% was studied. Figures 8A and 8B compare the MS intensities of the reference glycoforms and their adduct forms obtained with TFA or DFA at 0.05% both coupled with AIF mode at 10 eV and also TFA at 0.05% without AIF provided as reference conditions of this study. Using AIF and moving from TFA to DFA led to mainly the absence of adduct form detection. In comparison with the initial conditions, the MS signal was increased with a factor 3 to 11 for hCGα glycoforms and 6 to 23 for hCGβ glycoforms. The dissociation of adduct form represents a major advance in the data treatment process, not only in terms of time saved, but also in terms of peak intensity, which may enable the detection of a greater number of glycoforms, particularly those of low abundance.

## 3.4 Evaluation of the gain in the number of glycoforms detected

To summarize, the use of DFA at 0.05% coupled with 10 eV AIF mode prevents from the formation and detection of adduct forms and thereby increases the MS signal intensities for the glycoforms of interest, which appears to be a major advance. However, the chromatographic separation of the hCG glycoforms was slightly degraded by the replacement of TFA by DFA, which can make ionization of some glycoforms more difficult. To be sure that these new analytical conditions give better results that the ones we previously published [23], the total number of detected glycoforms was determined by applying both methods. To achieve this, manual data processing was carefully performed. Multiple criteria were implemented for this. First of all, a minimum intensity threshold was set for the isotopic patterns, as any pattern with a maximum intensity lower than $10^4$ was not considered. Additionally, several patterns overlapped (*i.e*., two isotopic patterns with overlapping peaks that can introduce interference and possibly incorrect information on the maximum isotopic peak) and were not considered for attribution. Lastly, any poorly defined isotopic pattern was excluded during this data processing. It is important to note that these parameters are drastic and may induce some loss of information, but this approach, despite being time-consuming, ensures that no incorrect data is interpreted (noise, MS artefact, etc.). Using 0.05% of TFA and analyzing the same recombinant hCG-based drug, the number of glycoforms detected was 42 for hCGα and 33 for hCGβ [23]. Using 0.05%DFA and the use of the 10 eV AIF mode, 76 hCGα and 200 hCGβ glycoforms were detected. All the detected glycoforms are detailed in Tables 2 and 3 (note that a glycoform was considered when it was detected on 3 successive independent nano-LC-HRMS analyses). This constitutes a strong improvement in the hCG glycoform characterization.

# 4. Conclusion and perspectives

In this study, the nano-LC-HRMS analytical method previously developed was further optimized in order to find the best compromise between the separation of the hCG glycoforms, the non-detection of adduct forms, and an increase in sensitivity leading to a higher number of glycoforms detected. The optimization was carried out along several parameters, the nano-LC ion-pairing agent nature and content and dissociation methods inherent of the mass spectrometer. As illustrated in the study, the ion pairing agent has a strong influence on the separation of the species but also on their ionization and adduct formation, whereas the dissociation method of the mass spectrometer mainly influences on the adduct form dissociation and detection. Using DFA at 0.05% coupled with AIF mode at 10 eV drastically reduced the detection of adduct form and senhanced the MS peak intensities. The optimized method allowed the detection of a significantly higher number of hCG glycoforms, by a factor two for hCGα and 6 for hCGβ. A better characterization of a sample containing hCG should facilitate the potential identification of some hCG glycoforms which could be biomarkers of pregnancy pathologies. The application of the optimized nano-LC-HRMS method to other glycoproteins and real biological samples constitutes therefore the main perspective of this study.

## Statement and Declarations

Competing interests: The authors have no competing interests to declare that are relevant to the content of this article. Valérie Pichon is member of ABC’s International Advisory Board but was not involved in the peer review of this paper.

Data availability statement: data are available from the authors by request

Author contribution statement

Pierre Besson-Magdelain: conceptualization, methodology, formal analysis, writing—original draft preparation

Christophe Chendo: conceptualization, methodology, writing—review and editing

Audrey Combès: conceptualization, methodology, writing—review and editing, funding acquisition

Valérie Pichon: conceptualization, methodology, writing—review and editing, supervision, funding acquisition

Nathalie Delaunay: conceptualization, methodology, writing—review and editing, supervision, funding acquisition

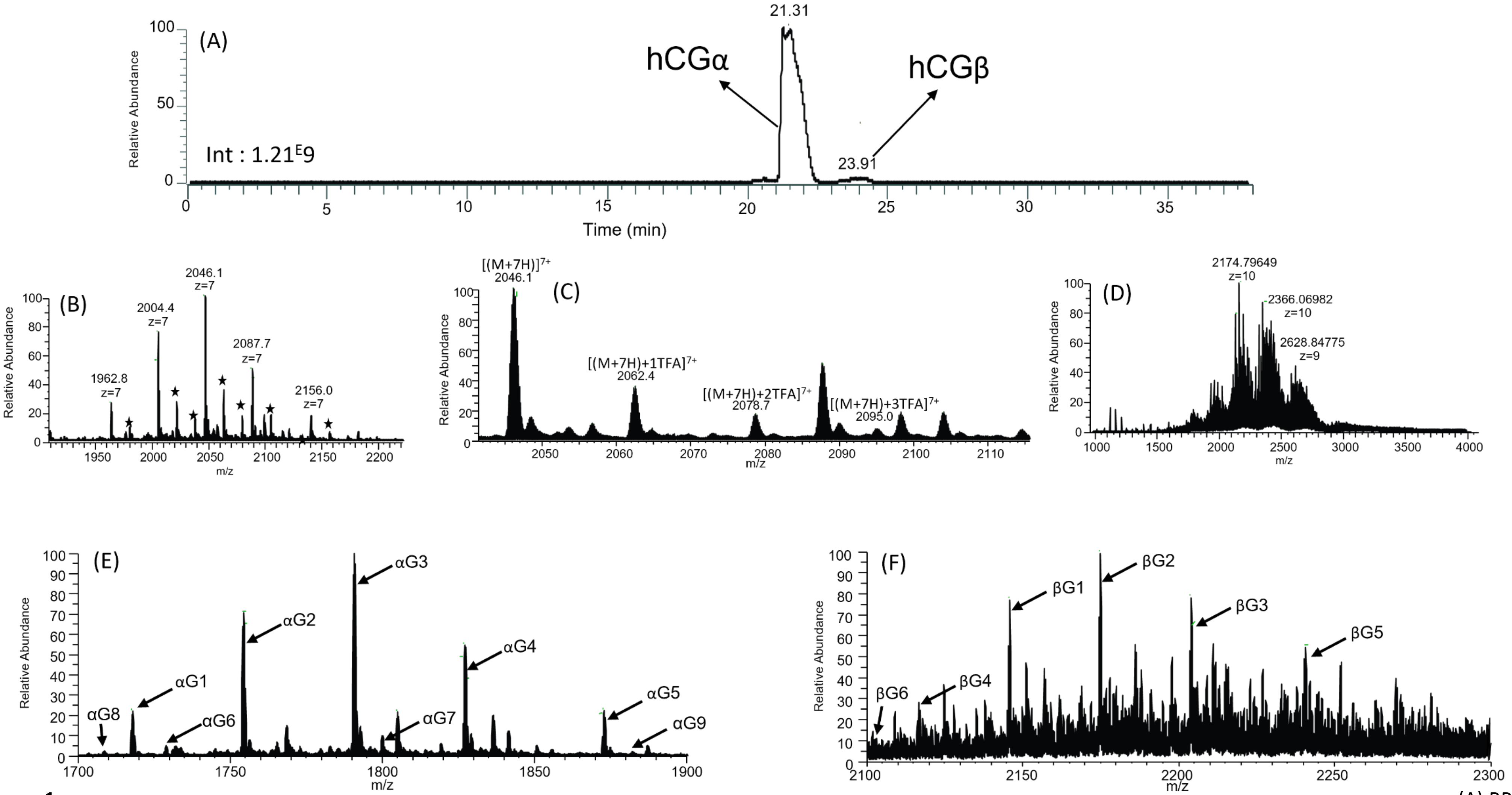

**Figure 1:** (A) BPC obtained by nano-LC-HRMS analysis of hCG at a concentration of 100 $\mu g.mL^{-1}$ using TFA at 0.05%. (B) Average MS spectrum of the peak massif corresponding to hCGα glycoforms zoomed on charge state z= +7 with black stars corresponding to multiple adduct forms ($t_R$: 20.0 min – 22.7 min). (C) Zoom on the most intense glycoforms for z= +7 and the three adducts associated. (D) Average MS spectrum of the peak massif corresponding to hCGβ glycoforms ($t_R$: 23.0 min – 25.5 min). (E) MS spectrum of hCGα area zoomed on charge state z= +8 and the reference glycoforms (αG1 – αG9). (F) MS spectrum of hCGβ area zoomed on charge state z= +10 and the reference glycoforms (βG1 – βG6).

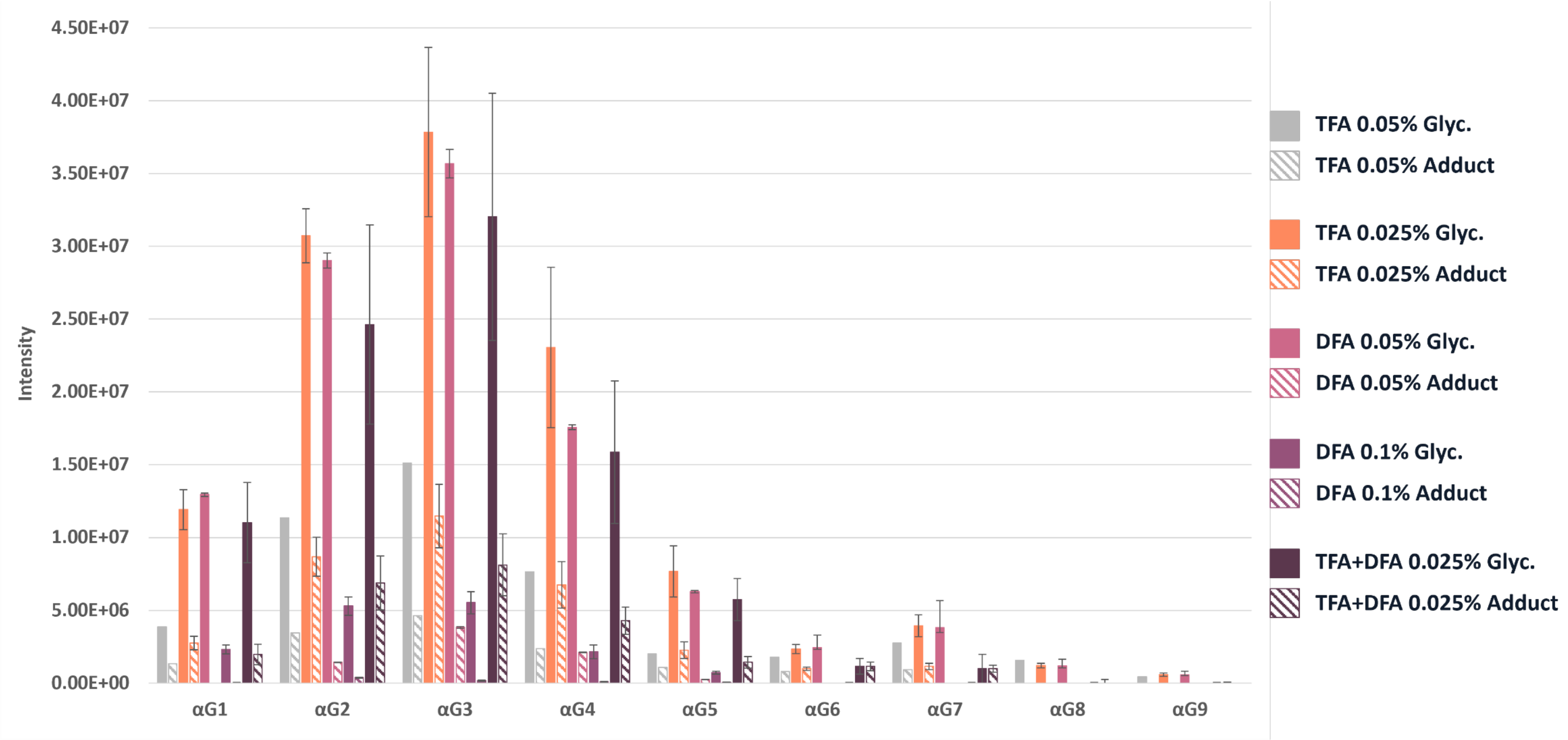

Figure 2: Sum of the intensities of the 3 most intense MS peaks at 3 different charge states (z= +6 to +8 for TFA and z = +7 to +9 for DFA) for the hCGα reference glycoforms and their corresponding adduct forms using TFA at 0.05%, TFA at 0.025%, DFA at 0.05%, DFA at 0.1% and TFA/DFA mixture, each at 0.025%(n=3). Nano-LC-HRMS conditions: see section 2.3. Data processing method: see section 2.4.

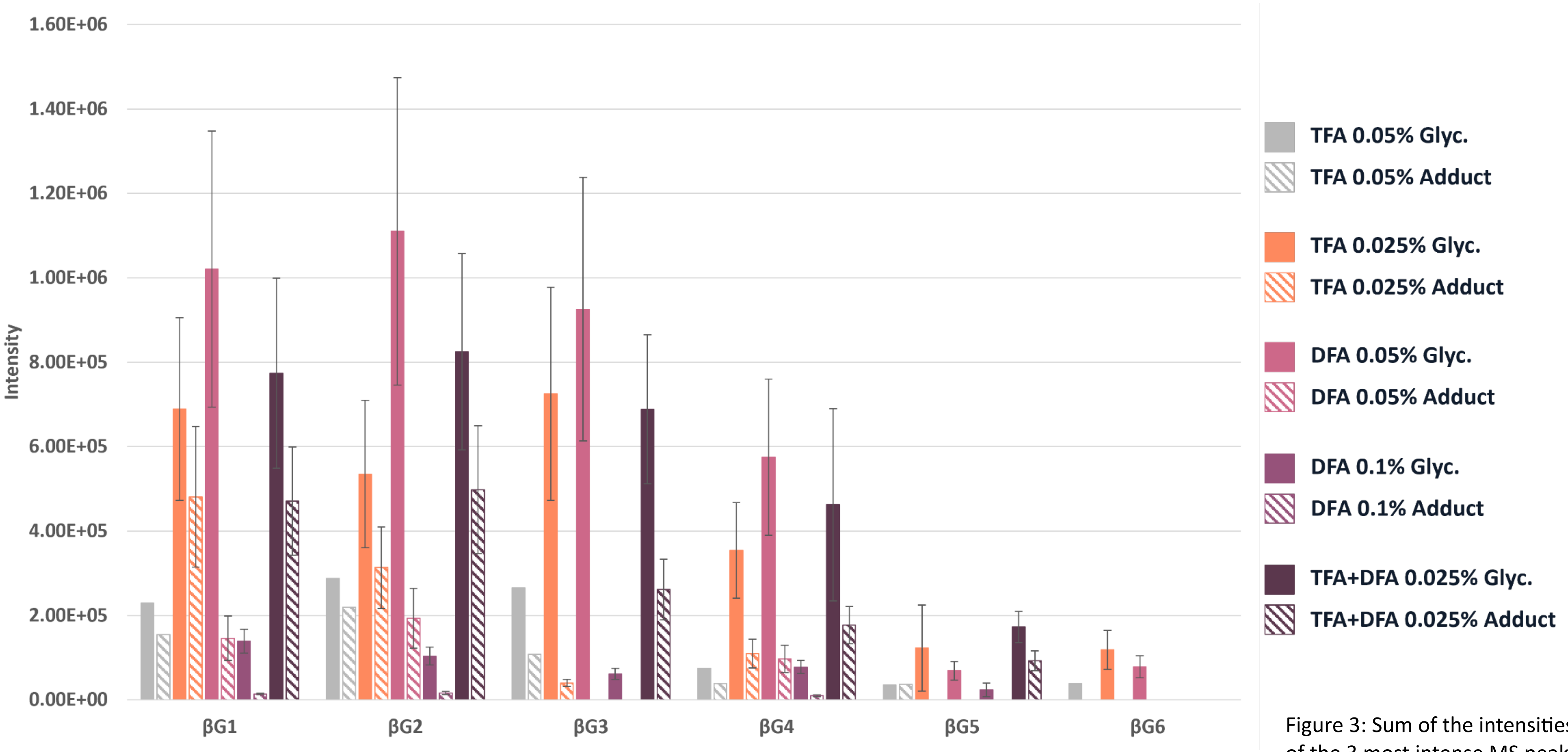

Figure 3: Sum of the intensities of the 3 most intense MS peaks at 3 different charge states ($z = +6$ to $+8$ for TFA and $z = +7$ to $+9$ for DFA) for the hCGβ reference glycoforms and their corresponding adduct forms using TFA at 0.05%, TFA at 0.025%, DFA at 0.05%, DFA at 0.1% and TFA/DFA mixture, each at 0.025% (n=3). Nano-LC-HRMS conditions: see section 2.3. Data processing method: see section 2.4.

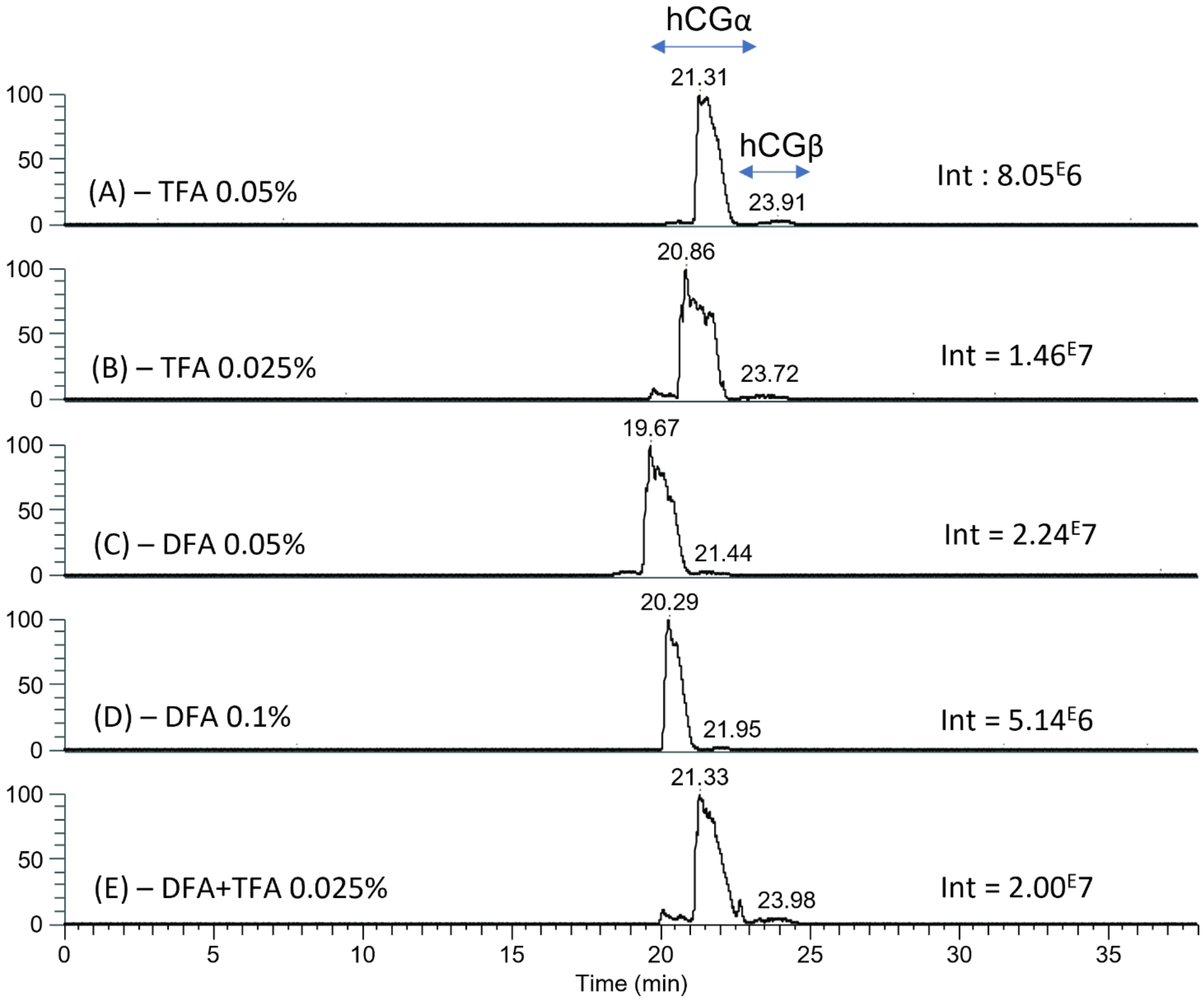

Figure 4: BPCs obtained by nano-LC-HRMS analysis of hCG at a concentration of 100 $\mu g.mL^{-1}$ using (A) TFA at 0.05%, (B) TFA at 0.025%, (C) DFA at 0.05%, (D) DFA at 0.1%, and (E) TFA/DFA mixture, each at 0.025%. For other nano-LC-HRMS conditions, see section 2.3.

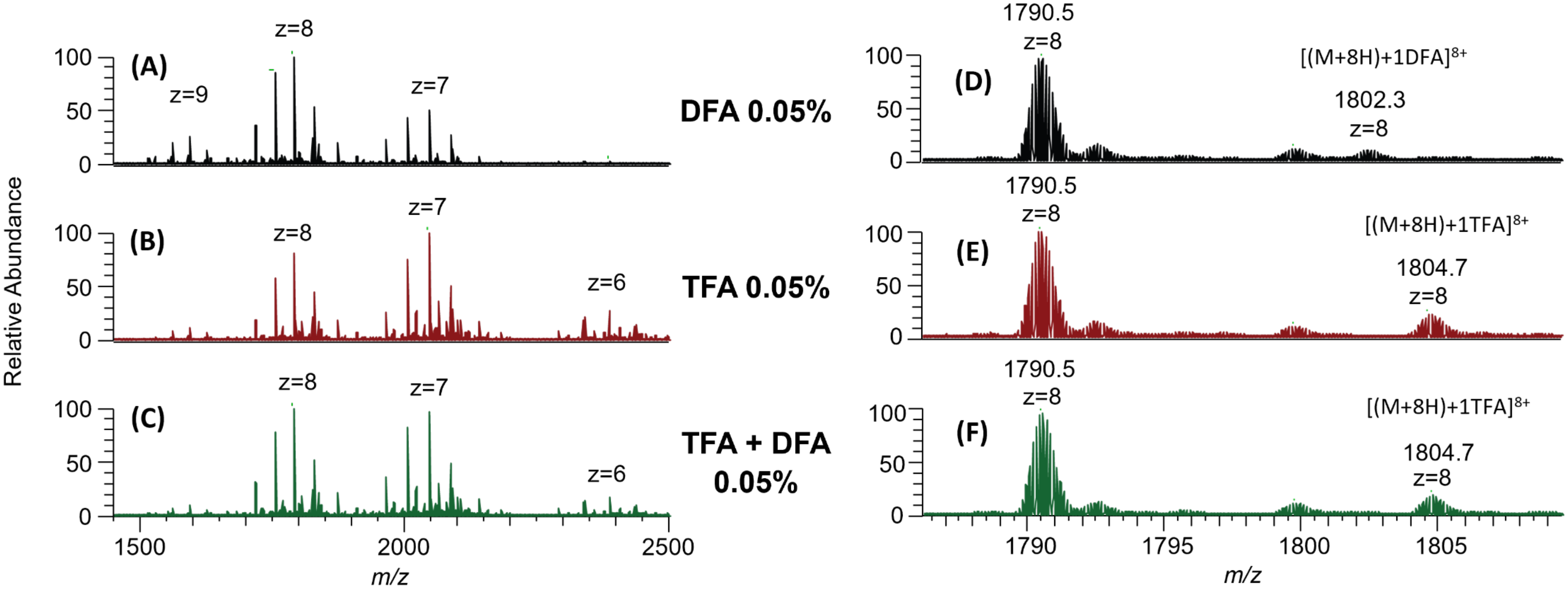

Figure 2: Average mass spectra of the chromatographic peak massif corresponding to the hCGα glycoforms using (A) DFA at 0.05% ($t_R$: 19.3– 21 min), (B) TFA at 0.05% ($t_R$: 20.0– 22.7 min) or (C) a of DFA/TFA mixture, each at 0.025% ($t_R$: 20.9– 22.7 min). Zoom on the most intense glycoform ions for z= +8 and the first adduct associated with one molecule of ion-pairing agent without dissociation method: (D) DFA at 0.05%, (E) TFA at 0.05% or (F) TFA/DFA mixture, each at 0.025%. Nano-LC-HRMS conditions: see section 2.3.

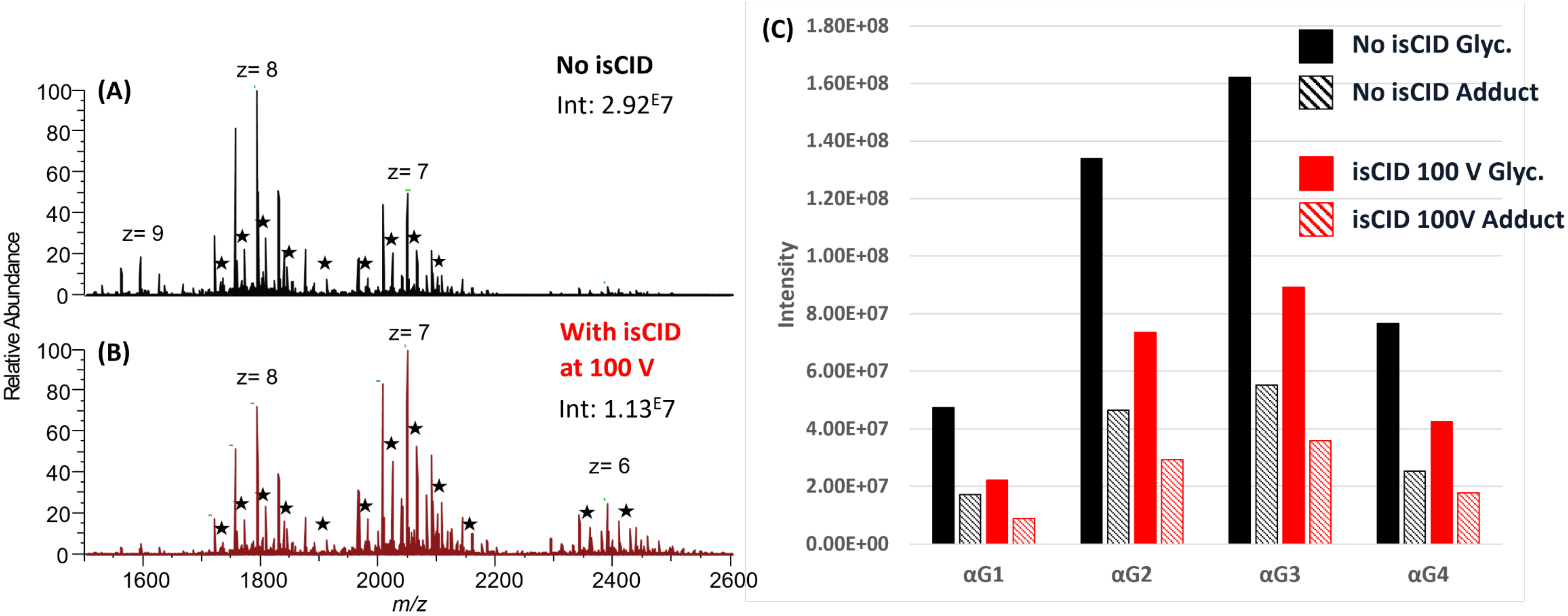

Figure 3: Average mass spectra of the chromatographic peak massif corresponding to the hCGα glycoforms using TFA at 0.05% (A) without dissociation method ($t_R$: 20.9–24.1 min) or (B) coupled with isCID at 100 V ($t_R$: 21.2– 24.3 min). (C) Sum of the intensities of the 3 most intense peaks on 3 charge states of the 4 intense hCGα glycoforms of reference. Black stars: adduct forms. Nano-LC-HRMS instrumental method: see section 2.3. Data processing method: see section 2.4.

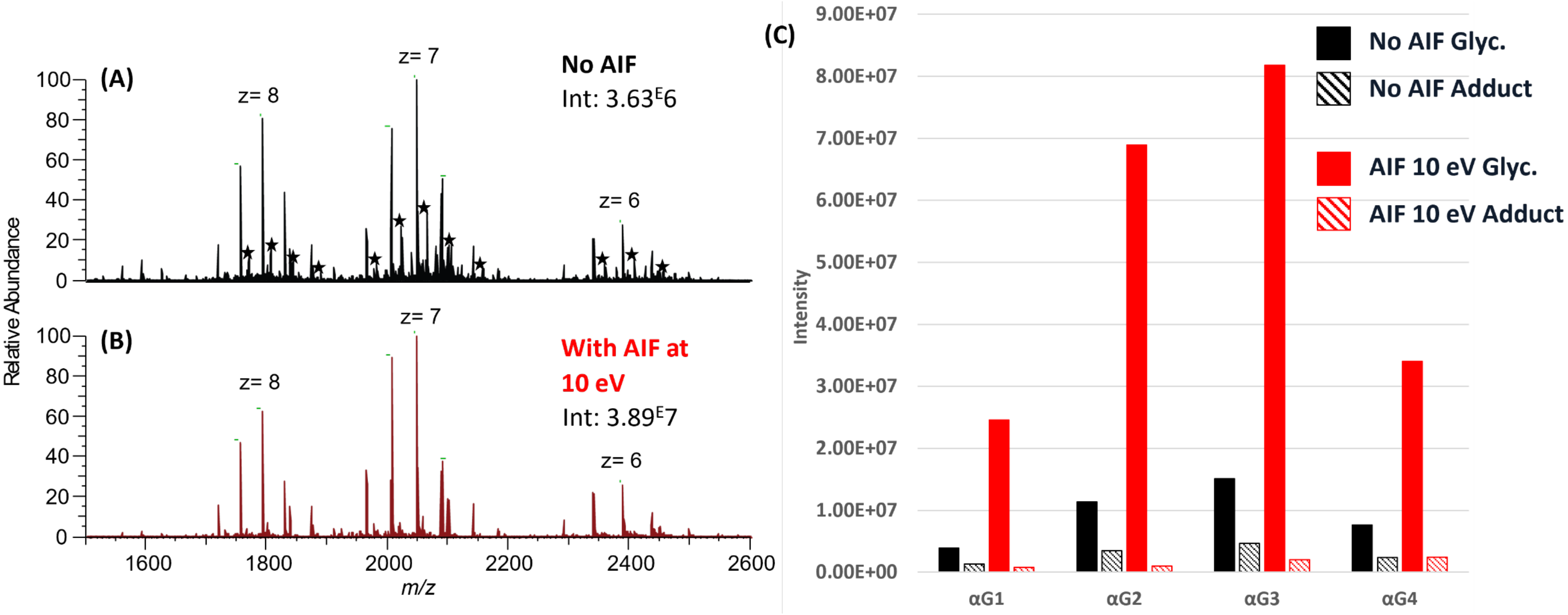

Figure 4: Average mass spectra of the chromatographic peak massif corresponding to the hCGα glycoforms using TFA at 0.05% (A) without dissociation method ($t_R$: 20.0– 22.7 min) or (B) coupled with AIF at 10 eV ($t_R$: 20.5 – 23.2 min). (C) Sum of the intensities of the 3 most intense peaks on 3 charge states of the 4 intense hCGα glycoforms of reference. Black stars: adduct forms. Nano-LC-HRMS conditions: see section 2.3. Data processing method: see section 2.4.

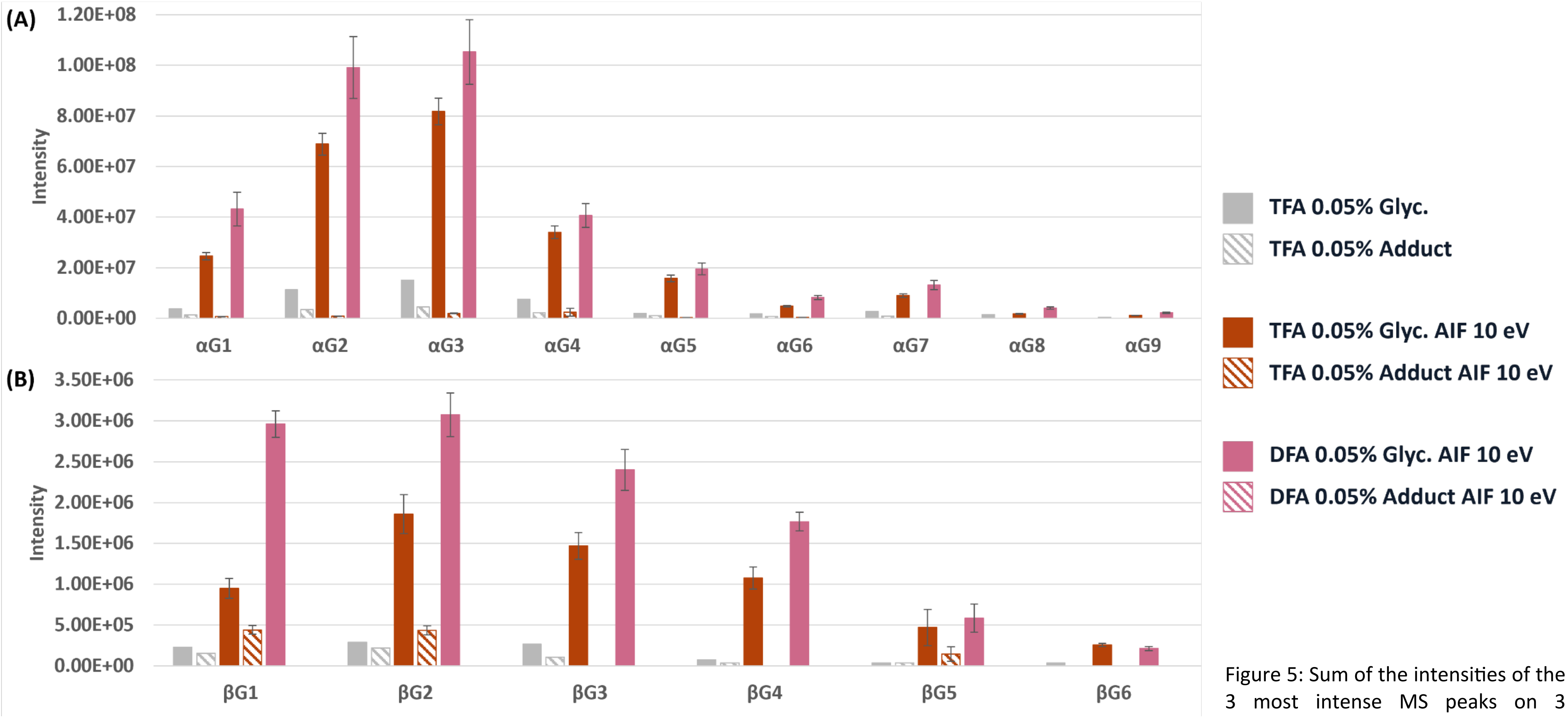

Figure 5: Sum of the intensities of the 3 most intense MS peaks on 3 different charge states of reference (A) hCGα and (B) hCGβ glycoforms using TFA at 0.05%, TFA at 0.05% plus AIF mode at 10 eV and DFA at 0.05% plus AIF at 10 eV (n=3). Nano-LC-HRMS conditions: see section 2.3. Data processing method : see section 2.4.

Table 1: Theoretical maximum isotopic mass of hCGα and hCGβ glycoforms used as reference plus their retention times and their EIC peak intensity with their RSD values analyzing hCG by nano-LC-HRMS with 0.05% DFA (n=3). Other nano-LC-HRMS conditions: see section 2.3.

| Glycoform of reference | Theoretical maximum isotopic mass | Retention time (min) | EIC peak Intensity (RSD) |
| --- | --- | --- | --- |
| αG1 | 13732.86585 | 19.56 ± 0.04 | 1.65E+7 (2%) |
| αG2 | 14023.96143 | 19.68 ± 0.02 | 2.50E+7 (3%) |
| αG3 | 14316.05886 | 20.06 ± 0.07 | 2.02E+7 (4%) |
| αG4 | 14607.15445 | 20.37 ± 0.01 | 1.49E+7 (3%) |
| αG5 | 14972.28687 | 20.24 ± 0.00 | 3.98E+6 (3%) |
| αG6 | 13820.88195 | 19.77 ± 0.04 | 2.54E+6 (11%) |
| αG7 | 14389.09569 | 19.61 ± 0.05 | 3.96E+6 (1%) |
| αG8 | 13658.82902 | 19.81 ± 0.02 | 1.28E+6 (7%) |
| αG9 | 15046.32370 | 19.70 ± 0.04 | 6.46E+5 (17%) |
| βG1 | 21446.84234 | 21.49 ± 0.02 | 6.16E+5 (13%) |
| βG2 | 21735.88458 | 21.69 ± 0.09 | 5.62E+5 (6%) |
| βG3 | 21154.60470 | 21.82 ± 0.11 | 4.70E+5 (5%) |
| βG4 | 22029.03345 | 21.36 ± 0.04 | 4.08E+5 (8%) |
| βG5 | 22393.02373 | 20.97 ± 0.02 | 3.58E+5 (5%) |
| βG6 | 20497.37413 | 21.19 ± 0.03 | 1.31E+5 (6%) |

Table 2: Compilation of all the identified hCGα glycoforms in the hCG sample analyzed by nano-LC-HRMS using DFA at 0.05% and the AIF mode (10 eV): elemental composition, proposed monosaccharide composition, theoretical maximum isotopic mass, theoretical monoisotopic mass, and the error in ppm.

| Elemental composition | Proposed monosaccharide composition | Theoretical maximum isotopic mass | Theoretical monoisotopic mass | Mean error (ppm) |
| --- | --- | --- | --- | --- |
| $C_{499}H_{774}N_{126}O_{179}S_{13}$ | HexNAc(4)Hex(5)NeuAc(0) | 11818.18590 | 11811.17054 | +1.4 |
| $C_{510}H_{791}N_{127}O_{187}S_{13}$ | HexNAc(4)Hex(5)NeuAc(1) | 12109.28150 | 12102.26595 | +0.3 |
| $C_{521}H_{808}N_{128}O_{195}S_{13}$ | HexNAc(4)Hex(5)NeuAc(2) | 12401.37879 | 12393.36167 | +0.3 |
| $C_{553}H_{863}N_{129}O_{219}S_{13}$ | HexNAc(7)Hex(10)NeuAc(0) | 13238.69077 | 13230.67277 | +0.4 |
| $C_{553}H_{864}N_{126}O_{224}S_{13}$ | HexNAc(4)Hex(14)NeuAc(0) | 13277.66401 | 13269.64595 | +0.8 |
| $C_{556}H_{867}N_{129}O_{222}S_{13}$ | HexNAc(6)Hex(10)NeuAc(1) | 13326.70687 | 13318.68882 | 0.0 |
| $C_{558}H_{870}N_{130}O_{222}S_{13}$ | HexNAc(7)Hex(9)NeuAc(1) | 13367.73344 | 13359.71536 | -0.7 |
| $C_{560}H_{873}N_{131}O_{222}S_{13}$ | HexNAc(8)Hex(8)NeuAc(1) | 13408.76000 | 13400.74191 | -0.5 |
| $C_{561}H_{876}N_{130}O_{224}S_{13}$ | HexNAc(8)Hex(10)NeuAc(0) | 13441.77027 | 13433.75214 | -0.3 |
| $C_{562}H_{877}N_{129}O_{227}S_{13}$ | HexNAc(6)Hex(11)NeuAc(1) | 13488.75980 | 13480.74164 | 0.0 |
| $C_{564}H_{880}N_{130}O_{227}S_{13}$ | HexNAc(7)Hex(10)NeuAc(1) | 13529.78636 | 13521.76819 | 0.0 |
| $C_{564}H_{878}N_{130}O_{228}S_{13}$ | HexNAc(5)Hex(9)NeuAc(3) | 13543.76741 | 13535.74745 | 0.4 |
| $C_{567}H_{885}N_{133}O_{224}S_{13}$ | HexNAc(11)Hex(7)NeuAc(0) | 13564.84996 | 13556.83179 | -5.9 |
| $C_{564}H_{881}N_{127}O_{232}S_{13}$ | HexNAc(4)Hex(14)NeuAc(1) | 13566.75774 | 13560.74136 | -2.5 |
| $C_{566}H_{883}N_{131}O_{227}S_{13}$ | HexNAc(8)Hex(9)NeuAc(1) | 13750.81293 | 13562.79474 | +0.3 |
| $C_{566}H_{881}N_{131}O_{228}S_{13}$ | HexNAc(6)Hex(8)NeuAc(3) | 13584.79219 | 13576.7740 | +0.3 |
| $C_{567}H_{884}N_{130}O_{230}S_{13}$ | HexNAc(6)Hex(10)NeuAc(2) | 13617.80246 | 13609.78423 | -0.2 |
| $C_{569}H_{887}N_{131}O_{230}S_{13}$ | HexNAc(7)Hex(9)NeuAc(2) | 13658.82902 | 13650.81078 | +0.1 |
| $C_{570}H_{894}N_{133}O_{228}S_{13}$ | HexNAc(8)Hex(6)NeuAc(3) | 13666.84532 | 13658.82710 | -2.3 |
| $C_{570}H_{890}N_{130}O_{232}S_{13}$ | HexNAc(7)Hex(11)NeuAc(1) | 13691.83930 | 13683.82101 | +0.5 |
| $C_{572}H_{893}N_{131}O_{232}S_{13}$ | HexNAc(8)Hex(10)NeuAc(1) | 13732.86585 | 13724.84756 | -0.1 |
| $C_{574}H_{896}N_{132}O_{232}S_{13}$ | HexNAc(9)Hex(9)NeuAc(1) | 13773.89242 | 13765.87412 | -3.6 |
| $C_{574}H_{901}N_{132}O_{233}S_{13}$ | HexNAc(7)Hex(8)NeuAc(3) | 13787.87168 | 13779.85337 | -2.3 |
| $C_{576}H_{900}N_{130}O_{234}S_{13}$ | HexNAc(7)Hex(9)NeuAc(1)Fuc(3) | 13805.90746 | 13797.88909 | -0.3 |
| $C_{575}H_{899}N_{131}O_{234}S_{13}$ | HexNAc(9)Hex(11)NeuAc(0) | 13806.90268 | 13798.88434 | -1.9 |
| $C_{575}H_{897}N_{131}O_{235}S_{13}$ | HexNAc(7)Hex(10)NeuAc(2) | 13820.88195 | 13812.86360 | +0.4 |
| $C_{576}H_{900}N_{130}O_{237}S_{13}$ | HexNAc(7)Hex(12)NeuAc(1) | 13853.89221 | 13845.87383 | -2.1 |
| $C_{575}H_{898}N_{128}O_{240}S_{13}$ | HexNAc(4)Hex(14)NeuAc(2) | 13859.85518 | 13851.83678 | -0.8 |
| $C_{577}H_{900}N_{132}O_{235}S_{13}$ | HexNAc(8)Hex(9)NeuAc(2) | 13861.90851 | 13853.89015 | -3.9 |
| $C_{578}H_{903}N_{131}O_{236}S_{13}$ | HexNAc(8)Hex(10)NeuAc(1)Fuc(1) | 13878.92386 | 13870.90547 | -0.5 |
| $C_{580}H_{906}N_{132}O_{237}S_{13}$ | HexNAc(9)Hex(10)NeuAc(1) | 13935.94534 | 13927.92292 | -4.1 |
| $C_{580}H_{904}N_{132}O_{238}S_{13}$ | HexNAc(7)Hex(9)NeuAc(3) | 13949.92460 | 13941.90620 | -0.6 |
| $C_{581}H_{907}N_{131}O_{240}S_{13}$ | HexNAc(7)Hex(11)NeuAc(2) | 13982.93489 | 13974.91643 | -1.4 |
| $C_{583}H_{910}N_{132}O_{240}S_{13}$ | HexNAc(8)Hex(10)NeuAc(2) | 14023.96143 | 14015.94298 | +0.6 |
| $C_{585}H_{915}N_{133}O_{239}S_{13}$ | HexNAc(11)Hex(10)NeuAc(0) | 14051.00873 | 14042.99026 | 0.0 |
| $C_{585}H_{913}N_{133}O_{240}S_{13}$ | HexNAc(9)Hex(9)NeuAc(2) | 14064.98799 | 14056.96953 | -3.5 |
| $C_{585}H_{918}N_{133}O_{241}S_{13}$ | HexNAc(7)Hex(8)NeuAc(4) | 14078.96726 | 14070.94879 | -1.4 |
| $C_{586}H_{916}N_{132}O_{242}S_{13}$ | HexNAc(9)Hex(11)NeuAc(1) | 14097.99826 | 14089.97976 | +0.1 |
| $C_{586}H_{914}N_{132}O_{243}S_{13}$ | HexNAc(7)Hex(10)NeuAc(3) | 14112.97936 | 14103.95902 | +0.5 |
| $C_{589}H_{919}N_{135}O_{240}S_{13}$ | HexNAc(11)Hex(7)NeuAc(2) | 14148.04112 | 14139.02262 | -5.3 |
| $C_{589}H_{919}N_{135}O_{240}S_{13}$ | HexNAc(7)Hex(11)NeuAc(3) | 14148.04112 | 14139.02262 | +0.2 |
| $C_{588}H_{917}N_{133}O_{243}S_{13}$ | HexNAc(8)Hex(9)NeuAc(3) | 14154.00593 | 14144.98557 | -0.6 |
| $C_{589}H_{920}N_{132}O_{244}S_{13}$ | HexNAc(8)Hex(10)NeuAc(2)Fuc(1) | 14171.02128 | 14162.00089 | -3.8 |
| $C_{589}H_{920}N_{132}O_{245}S_{13}$ | HexNAc(8)Hex(11)NeuAc(2) | 14187.01620 | 14177.99580 | -2.6 |
| $C_{592}H_{925}N_{135}O_{242}S_{13}$ | HexNAc(12)Hex(8)NeuAc(1) | 14222.07979 | 14213.05940 | -5.8 |
| $C_{591}H_{923}N_{133}O_{245}S_{13}$ | HexNAc(9)Hex(10)NeuAc(2) | 14228.04276 | 14219.02235 | -5.6 |
| $C_{594}H_{929}N_{133}O_{247}S_{13}$ | HexNAc(10)Hex(11)NeuAc(1) | 14302.07960 | 14293.05913 | -3.6 |
| $C_{594}H_{927}N_{133}O_{248}S_{13}$ | HexNAc(8)Hex(10)NeuAc(3) | 14316.05886 | 14307.03839 | -0.2 |
| $C_{596}H_{932}N_{134}O_{247}S_{13}$ | HexNAc(11)Hex(10)NeuAc(1) | 14343.10616 | 14334.08567 | -0.3 |
| $C_{596}H_{938}N_{134}O_{248}S_{13}$ | HexNAc(9)Hex(9)NeuAc(3) | 14357.08543 | 14348.06494 | -2.8 |
| $C_{597}H_{933}N_{133}O_{250}S_{13}$ | HexNAc(9)Hex(11)NeuAc(2) | 14389.09569 | 14381.07517 | -1.1 |
| $C_{598}H_{933}N_{135}O_{248}S_{13}$ | HexNAc(10)Hex(8)NeuAc(3) | 14398.11199 | 14389.09149 | -3.6 |
| $C_{600}H_{936}N_{136}O_{248}S_{13}$ | HexNAc(11)Hex(7)NeuAc(3) | 14439.13856 | 14430.11804 | -6.6 |
| $C_{600}H_{937}N_{133}O_{252}S_{13}$ | HexNAc(8)Hex(10)NeuAc(3)Fuc(1) | 14462.11688 | 14453.09630 | -4.0 |
| $C_{600}H_{939}N_{133}O_{252}S_{13}$ | HexNAc(10)Hex(12)NeuAc(1) | 14464.13253 | 14455.11195 | -2.7 |
| $C_{600}H_{937}N_{133}O_{253}S_{13}$ | HexNAc(8)Hex(11)NeuAc(3) | 14478.11180 | 14469.09122 | +0.1 |
| $C_{603}H_{942}N_{136}O_{250}S_{13}$ | HexNAc(12)Hex(8)NeuAc(2) | 14513.17539 | 14504.15482 | -4.9 |
| $C_{604}H_{945}N_{135}O_{252}S_{13}$ | HexNAc(12)Hex(10)NeuAc(1) | 14546.18566 | 14537.16505 | -3.5 |
| $C_{603}H_{943}N_{133}O_{255}S_{13}$ | HexNAc(9)Hex(12)NeuAc(2) | 14552.14862 | 14543.12800 | -1.9 |
| $C_{605}H_{944}N_{134}O_{256}S_{13}$ | HexNAc(8)Hex(10)NeuAc(4) | 14607.15445 | 14598.13381 | -0.2 |
| $C_{606}H_{947}N_{133}O_{258}S_{13}$ | HexNAc(8)Hex(12)NeuAc(3) | 14640.16472 | 14631.14404 | +1.1 |
| $C_{607}H_{947}N_{135}O_{256}S_{13}$ | HexNAc(9)Hex(9)NeuAc(4) | 14648.18102 | 14639.16036 | -2.0 |
| $C_{608}H_{950}N_{134}O_{258}S_{13}$ | HexNAc(9)Hex(11)NeuAc(3) | 14681.19126 | 14672.17059 | +0.1 |
| $C_{611}H_{956}N_{134}O_{260}S_{13}$ | HexNAc(10)Hex(12)NeuAc(2) | 14755.22812 | 14746.20737 | -2.0 |
| $C_{611}H_{954}N_{134}O_{261}S_{13}$ | HexNAc(8)Hex(11)NeuAc(4) | 14769.20738 | 14760.18663 | -1.8 |
| $C_{614}H_{960}N_{134}O_{262}S_{13}$ | HexNAc(9)Hex(11)NeuAc(3)Fuc(1) | 14827.24930 | 14818.22850 | -3.2 |
| $C_{614}H_{962}N_{134}O_{262}S_{13}$ | HexNAc(11)Hex(13)NeuAc(1) | 14829.26485 | 14820.24415 | -1.6 |
| $C_{616}H_{961}N_{135}O_{264}S_{13}$ | HexNAc(8)Hex(10)NeuAc(5) | 14898.25189 | 14889.22923 | -4.3 |
| $C_{619}H_{967}N_{135}O_{268}S_{13}$ | HexNAc(9)Hex(11)NeuAc(4) | 14972.28687 | 14963.26601 | -0.5 |
| $C_{621}H_{970}N_{136}O_{266}S_{13}$ | HexNAc(10)Hex(10)NeuAc(4) | 15013.31343 | 15004.29255 | -2.3 |
| $C_{622}H_{973}N_{135}O_{268}S_{13}$ | HexNAc(10)Hex(12)NeuAc(3) | 15046.32370 | 15037.30279 | -2.0 |
| $C_{623}H_{967}N_{137}O_{269}S_{13}$ | HexNAc(5)Hex(6)NeuAc(10) | 15096.27779 | 15087.25690 | -0.6 |
| $C_{630}H_{984}N_{136}O_{274}S_{13}$ | HexNAc(9)Hex(11)NeuAc(5) | 15263.38245 | 15254.36142 | -0.5 |
| $C_{632}H_{987}N_{137}O_{274}S_{13}$ | HexNAc(10)Hex(10)NeuAc(5) | 15304.40901 | 15295.38797 | -2.9 |
| $C_{633}H_{990}N_{136}O_{276}S_{13}$ | HexNAc(10)Hex(12)NeuAc(4) | 15337.41928 | 15328.39820 | -1.8 |
| $C_{644}H_{1007}N_{137}O_{284}S_{13}$ | HexNAc(10)Hex(12)NeuAc(5) | 15628.51485 | 15619.49362 | -1.1 |

Table 3 : Compilation of all the identified hCGβ glycoforms in the hCG sample analyzed by nano-LC-HRMS using DFA at 0.05% and in AIF mode (10 eV): elemental composition, proposed monosaccharide composition, theoretical maximum isotopic mass, theoretical monoisotopic mass, and the error in ppm.

| Elemental Composition | Proposed monosaccharide composition | Theoritical maximum isotope mass | Theoritical Monoisotopic mass | Error (ppm) |
| --- | --- | --- | --- | --- |
| $C_{857}H_{1387}N_{211}O_{336}S_{13}$ | HexNAc(14)Hex(11)NeuAc(1) | 20438.45912 | 20426.43017 | -7.9 |
| $C_{856}H_{1384}N_{206}O_{345}S_{13}$ | HexNAc(6)Hex(16)NeuAc(4) | 20497.37413 | 20485.34555 | +4.7 |
| $C_{859}H_{1388}N_{206}O_{348}S_{13}$ | HexNAc(5)Hex(16)NeuAc(5) | 20585.39077 | 20573.36160 | +4.0 |
| $C_{878}H_{1419}N_{211}O_{355}S_{13}$ | HexNAc(11)Hex(13)NeuAc(4) | 21027.61537 | 21014.58394 | -2.4 |
| $C_{880}H_{1427}N_{209}O_{358}S_{13}$ | HexNAc(13)Hex(18)NeuAc(0) | 21079.65664 | 21066.62514 | -4.7 |
| $C_{882}H_{1429}N_{213}O_{353}S_{13}$ | HexNAc(17)Hex(13)NeuAc(0) | 21081.70996 | 21068.67852 | -6.8 |
| $C_{880}H_{1420}N_{212}O_{356}S_{13}$ | HexNAc(10)Hex(11)NeuAc(6) | 21082.62120 | 21069.58976 | -2.0 |
| $C_{880}H_{1428}N_{206}O_{363}S_{13}$ | HexNAc(10)Hex(22)NeuAc(0) | 21118.62988 | 21105.59832 | -6.2 |
| $C_{884}H_{1428}N_{214}O_{355}S_{13}$ | HexNAc(14)Hex(10)NeuAc(4) | 21150.69505 | 21137.66360 | -7.2 |
| $C_{881}H_{1424}N_{208}O_{363}S_{13}$ | HexNAc(7)Hex(17)NeuAc(5) | 21141.57317 | 21154.60470 | +2.9 |
| $C_{889}H_{1436}N_{212}O_{363}S_{13}$ | HexNAc(11)Hex(13)NeuAc(5) | 21318.71093 | 21305.67936 | +0.6 |
| $C_{888}H_{1439}N_{207}O_{369}S_{13}$ | HexNAc(9)Hex(21)NeuAc(2) | 21335.68861 | 21322.65656 | -0.2 |
| $C_{891}H_{1444}N_{210}O_{366}S_{13}$ | HexNAc(13)Hex(18)NeuAc(1) | 21370.75220 | 21357.72056 | -4.3 |
| $C_{894}H_{1450}N_{210}O_{368}S_{13}$ | HexNAc(14)Hex(19)NeuAc(0) | 21444.78902 | 21431.75734 | -2.7 |
| $C_{896}H_{1452}N_{214}O_{363}S_{13}$ | HexNAc(18)Hex(14)NeuAc(0) | 21446.84234 | 21433.81071 | -2.5 |
| $C_{895}H_{1448}N_{212}O_{367}S_{13}$ | HexNAc(13)Hex(15)NeuAc(3) | 21466.78458 | 21453.75292 | -2.1 |
| $C_{897}H_{1452}N_{210}O_{372}S_{13}$ | HexNAc(11)Hex(18)NeuAc(3) | 21546.78437 | 21533.75265 | -5.5 |
| $C_{900}H_{1460}N_{210}O_{373}S_{13}$ | HexNAc(14)Hex(20)NeuAc(0) | 21606.84193 | 21593.81016 | -2.7 |
| $C_{902}H_{1452}N_{214}O_{373}S_{13}$ | HexNAc(8)Hex(10)NeuAc(10) | 21678.79158 | 21665.75986 | -2.0 |
| $C_{905}H_{1467}N_{211}O_{376}S_{13}$ | HexNAc(14)Hex(19)NeuAc(1) | 21735.88458 | 21722.85275 | -5.0 |
| $C_{903}H_{1458}N_{210}O_{379}S_{13}$ | HexNAc(7)Hex(17)NeuAc(7) | 21736.79581 | 21723.76400 | +3.3 |
| $C_{907}H_{1469}N_{215}O_{371}S_{13}$ | HexNAc(18)Hex(14)NeuAc(1) | 21737.93790 | 21724.90613 | -5.4 |
| $C_{904}H_{1468}N_{206}O_{383}S_{13}$ | HexNAc(10)Hex(26)NeuAc(0) | 21766.84152 | 21753.80961 | -0.5 |
| $C_{905}H_{1461}N_{211}O_{379}S_{13}$ | HexNAc(8)Hex(16)NeuAc(7) | 21777.82237 | 21764.79055 | -1.7 |
| $C_{907}H_{1463}N_{215}O_{374}S_{13}$ | HexNAc(12)Hex(11)NeuAc(7) | 21779.87569 | 21766.84392 | -3.7 |
| $C_{906}H_{1464}N_{210}O_{381}S_{13}$ | HexNAc(8)Hex(18)NeuAc(6) | 21797.80078 | 21810.83263 | -0.6 |
| $C_{909}H_{1466}N_{216}O_{374}S_{13}$ | HexNAc(13)Hex(10)NeuAc(7) | 21807.87047 | 21820.90225 | -3.4 |
| $C_{908}H_{1464}N_{214}O_{377}S_{13}$ | HexNAc(10)Hex(12)NeuAc(8) | 21813.83342 | 21826.86310 | -0.9 |
| $C_{911}H_{1471}N_{217}O_{373}S_{13}$ | HexNAc(16)Hex(10)NeuAc(5) | 21834.91775 | 21847.94954 | -5.9 |
| $C_{911}H_{1477}N_{211}O_{381}S_{13}$ | HexNAc(14)Hex(20)NeuAc(1) | 21884.90558 | 21897.93748 | -2.7 |
| $C_{913}H_{1479}N_{215}O_{376}S_{13}$ | HexNAc(18)Hex(15)NeuAc(1) | 21886.95895 | 21899.99081 | -6.4 |
| $C_{913}H_{1477}N_{215}O_{377}S_{13}$ | HexNAc(16)Hex(14)NeuAc(3) | 21900.93822 | 21913.97007 | -5.8 |
| $C_{913}H_{1475}N_{215}O_{378}S_{13}$ | HexNAc(14)Hex(13)NeuAc(5) | 21914.91748 | 21927.94934 | -5.4 |
| $C_{912}H_{1471}N_{213}O_{382}S_{13}$ | HexNAc(9)Hex(14)NeuAc(8) | 21934.85969 | 21947.89157 | -1.8 |
| $C_{914}H_{1474}N_{214}O_{382}S_{13}$ | HexNAc(10)Hex(13)NeuAc(8) | 21975.88624 | 21988.91813 | -2.3 |
| $C_{915}H_{1481}N_{213}O_{382}S_{13}$ | HexNAc(14)Hex(17)NeuAc(3) | 21980.93794 | 21993.96986 | -3.4 |
| $C_{915}H_{1474}N_{216}O_{380}S_{13}$ | HexNAc(11)Hex(10)NeuAc(9) | 21983.90256 | 21996.93442 | -1.3 |
| $C_{918}H_{1490}N_{210}O_{384}S_{13}$ | HexNAc(14)Hex(19)NeuAc(0)Fuc(4) | 22015.98897 | 22029.02099 | -5.8 |
| $C_{918}H_{1486}N_{216}O_{379}S_{13}$ | HexNAc(18)Hex(14)NeuAc(2) | 22016.00154 | 22029.03345 | -6.2 |
| $C_{916}H_{1477}N_{215}O_{382}S_{13}$ | HexNAc(11)Hex(12)NeuAc(8) | 22016.91279 | 22029.94469 | -1.0 |
| $C_{915}H_{1475}N_{213}O_{385}S_{13}$ | HexNAc(8)Hex(14)NeuAc(9) | 22022.87573 | 22035.90766 | +1.0 |
| $C_{914}H_{1485}N_{205}O_{393}S_{13}$ | HexNAc(9)Hex(29)NeuAc(0) | 22036.88871 | 22049.92077 | -4.6 |
| $C_{915}H_{1485}N_{207}O_{391}S_{13}$ | HexNAc(10)Hex(26)NeuAc(1) | 22044.90503 | 22057.93707 | -2.8 |
| $C_{918}H_{1487}N_{213}O_{384}S_{13}$ | HexNAc(15)Hex(18)NeuAc(2) | 22054.97472 | 22068.00669 | -9.0 |
| $C_{916}H_{1478}N_{212}O_{387}S_{13}$ | HexNAc(8)Hex(16)NeuAc(8) | 22055.88596 | 22068.91792 | -1.8 |
| $C_{917}H_{1483}N_{211}O_{388}S_{13}$ | HexNAc(10)Hex(19)NeuAc(5) | 22074.91693 | 22087.94892 | -2.5 |
| $C_{917}H_{1488}N_{208}O_{391}S_{13}$ | HexNAc(11)Hex(25)NeuAc(1) | 22085.93158 | 22098.96363 | -2.8 |
| $C_{917}H_{1481}N_{211}O_{389}S_{13}$ | HexNAc(8)Hex(18)NeuAc(7) | 22088.89620 | 22101.92818 | +0.6 |
| $C_{921}H_{1490}N_{216}O_{382}S_{13}$ | HexNAc(17)Hex(14)NeuAc(3) | 22104.01759 | 22117.04954 | -4.3 |
| $C_{918}H_{1486}N_{210}O_{390}S_{13}$ | HexNAc(10)Hex(21)NeuAc(4) | 22107.92716 | 22120.95918 | -2.6 |
| $C_{919}H_{1487}N_{209}O_{393}S_{13}$ | HexNAc(8)Hex(22)NeuAc(5) | 22154.91666 | 22167.94871 | -1.2 |
| $C_{922}H_{1489}N_{215}O_{386}S_{13}$ | HexNAc(13)Hex(14)NeuAc(6) | 22164.98635 | 22178.01833 | -4.1 |
| $C_{920}H_{1492}N_{208}O_{394}S_{13}$ | HexNAc(10)Hex(25)NeuAc(2) | 22173.94762 | 22186.97971 | -0.5 |
| $C_{920}H_{1490}N_{208}O_{395}S_{13}$ | HexNAc(8)Hex(24)NeuAc(4) | 22187.92689 | 22200.95898 | +0.8 |
| $C_{924}H_{1500}N_{210}O_{393}S_{13}$ | HexNAc(14)Hex(24)NeuAc(0) | 22242.02145 | 22255.05356 | -3.9 |
| $C_{922}H_{1496}N_{206}O_{399}S_{13}$ | HexNAc(8)Hex(28)NeuAc(2) | 22253.94735 | 22266.97950 | +1.4 |
| $C_{924}H_{1496}N_{210}O_{395}S_{13}$ | HexNAc(10)Hex(22)NeuAc(4) | 22269.97998 | 22283.01209 | -1.9 |
| $C_{924}H_{1499}N_{207}O_{399}S_{13}$ | HexNAc(9)Hex(27)NeuAc(2) | 22294.97390 | 22308.00606 | -1.5 |
| $C_{929}H_{1503}N_{217}O_{387}S_{13}$ | HexNAc(18)Hex(14)NeuAc(3) | 22307.09696 | 22320.12700 | -7.4 |
| $C_{929}H_{1507}N_{211}O_{393}S_{13}$ | HexNAc(14)Hex(20)NeuAc(1)Fuc(3) | 22323.07930 | 22336.11146 | -5.7 |
| $C_{928}H_{1506}N_{212}O_{393}S_{13}$ | HexNAc(16)Hex(22)NeuAc(0) | 22324.07455 | 22337.10668 | -5.2 |
| $C_{926}H_{1497}N_{211}O_{396}S_{13}$ | HexNAc(9)Hex(20)NeuAc(6) | 22324.98580 | 22338.01791 | -3.8 |
| $C_{929}H_{1504}N_{214}O_{392}S_{13}$ | HexNAc(15)Hex(18)NeuAc(3) | 22346.07014 | 22359.10223 | -5.7 |
| $C_{930}H_{1504}N_{216}O_{390}S_{13}$ | HexNAc(16)Hex(15)NeuAc(4) | 22354.08646 | 22367.11853 | -4.5 |
| $C_{930}H_{1509}N_{213}O_{393}S_{13}$ | HexNAc(17)Hex(21)NeuAc(0) | 22365.10110 | 22378.13323 | -5.4 |
| $C_{928}H_{1498}N_{212}O_{397}S_{13}$ | HexNAc(8)Hex(18)NeuAc(8) | 22379.99161 | 22393.02373 | -0.1 |
| $C_{932}H_{1509}N_{217}O_{389}S_{13}$ | HexNAc(19)Hex(15)NeuAc(2) | 22381.13374 | 22394.16582 | -7.1 |
| $C_{931}H_{1507}N_{215}O_{392}S_{13}$ | HexNAc(16)Hex(17)NeuAc(3) | 22387.09669 | 22400.12879 | -5.7 |
| $C_{930}H_{1498}N_{216}O_{393}S_{13}$ | HexNAc(10)Hex(12)NeuAc(10) | 22396.02425 | 22409.05632 | -0.7 |
| $C_{934}H_{1512}N_{218}O_{389}S_{13}$ | HexNAc(20)Hex(14)NeuAc(2) | 22422.16029 | 22435.19238 | -5.8 |
| $C_{931}H_{1509}N_{209}O_{402}S_{13}$ | HexNAc(10)Hex(25)NeuAc(3) | 22465.04304 | 22478.07526 | -2.0 |
| $C_{937}H_{1513}N_{221}O_{388}S_{13}$ | HexNAc(20)Hex(9)NeuAc(5) | 22485.18242 | 22498.21449 | -7.5 |
| $C_{934}H_{1512}N_{212}O_{400}S_{13}$ | HexNAc(12)Hex(21)NeuAc(4) | 22514.08591 | 22527.11811 | -2.0 |
| $C_{933}H_{1515}N_{207}O_{406}S_{13}$ | HexNAc(10)Hex(29)NeuAc(1) | 22531.06350 | 22544.09578 | -2.8 |
| $C_{936}H_{1517}N_{213}O_{399}S_{13}$ | HexNAc(15)Hex(21)NeuAc(2) | 22541.13319 | 22554.16540 | -6.7 |
| $C_{938}H_{1512}N_{220}O_{392}S_{13}$ | HexNAc(16)Hex(9)NeuAc(8) | 22546.15118 | 22559.18323 | -4.4 |
| $C_{938}H_{1514}N_{214}O_{402}S_{13}$ | HexNAc(10)Hex(17)NeuAc(8) | 22624.09753 | 22637.12759 | 0.0 |
| $C_{941}H_{1516}N_{220}O_{395}S_{13}$ | HexNAc(15)Hex(9)NeuAc(9) | 22634.16723 | 22647.19937 | -3.9 |
| $C_{939}H_{1524}N_{210}O_{406}S_{13}$ | HexNAc(13)Hex(26)NeuAc(1) | 22654.14315 | 22667.17545 | -3.7 |
| $C_{939}H_{1515}N_{213}O_{405}S_{13}$ | HexNAc(8)Hex(18)NeuAc(9) | 22671.08703 | 22684.11928 | -0.1 |
| $C_{943}H_{1526}N_{218}O_{397}S_{13}$ | HexNAc(19)Hex(15)NeuAc(3) | 22672.22916 | 22685.26136 | -5.8 |
| $C_{938}H_{1520}N_{208}O_{410}S_{13}$ | HexNAc(8)Hex(27)NeuAc(4) | 22674.08536 | 22687.11769 | +1.4 |
| $C_{940}H_{1520}N_{212}O_{406}S_{13}$ | HexNAc(10)Hex(21)NeuAc(6) | 22690.11799 | 22703.15027 | +0.3 |
| $C_{944}H_{1524}N_{220}O_{396}S_{13}$ | HexNAc(18)Hex(11)NeuAc(6) | 22694.22474 | 22707.25692 | -5.4 |
| $C_{943}H_{1525}N_{215}O_{403}S_{13}$ | HexNAc(14)Hex(18)NeuAc(5) | 22725.18160 | 22783.21386 | -1.1 |
| $C_{942}H_{1521}N_{213}O_{407}S_{13}$ | HexNAc(9)Hex(19)NeuAc(8) | 22745.12381 | 22758.15610 | -1.0 |
| $C_{942}H_{1526}N_{210}O_{410}S_{13}$ | HexNAc(10)Hex(25)NeuAc(4) | 22756.13845 | 22769.17080 | -0.5 |
| $C_{943}H_{1526}N_{212}O_{408}S_{13}$ | HexNAc(11)Hex(22)NeuAc(5) | 22764.15477 | 22777.18709 | -4.1 |
| $C_{946}H_{1533}N_{215}O_{404}S_{13}$ | HexNAc(17)Hex(20)NeuAc(2) | 22785.23911 | 22798.27142 | -4.9 |
| $C_{945}H_{1524}N_{216}O_{405}S_{13}$ | HexNAc(11)Hex(15)NeuAc(9) | 22794.16668 | 22807.19895 | -3.4 |
| $C_{948}H_{1531}N_{219}O_{401}S_{13}$ | HexNAc(17)Hex(13)NeuAc(6) | 22815.25101 | 22828.28327 | -6.6 |
| $C_{944}H_{1530}N_{208}O_{415}S_{13}$ | HexNAc(8)Hex(28)NeuAc(4) | 22836.13818 | 22849.17059 | -0.1 |
| $C_{945}H_{1530}N_{210}O_{413}S_{13}$ | HexNAc(9)Hex(25)NeuAc(5) | 22844.15450 | 22857.18688 | -1.7 |
| $C_{948}H_{1532}N_{216}O_{406}S_{13}$ | HexNAc(14)Hex(17)NeuAc(6) | 22854.22420 | 22868.25864 | -2.5 |
| $C_{950}H_{1533}N_{217}O_{407}S_{13}$ | HexNAc(13)Hex(15)NeuAc(8) | 22909.23000 | 22923.26447 | +0.8 |
| $C_{947}H_{1536}N_{208}O_{417}S_{13}$ | HexNAc(9)Hex(29)NeuAc(3) | 22910.17496 | 22924.20956 | +0.6 |
| $C_{949}H_{1536}N_{212}O_{413}S_{13}$ | HexNAc(11)Hex(23)NeuAc(5) | 22926.20760 | 22940.24214 | -0.1 |
| $C_{950}H_{1541}N_{211}O_{414}S_{13}$ | HexNAc(13)Hex(26)NeuAc(2) | 22945.23856 | 22959.27314 | -5.4 |
| $C_{951}H_{1535}N_{213}O_{413}S_{13}$ | HexNAc(8)Hex(18)NeuAc(9)Fuc(2) | 22963.20285 | 22977.23740 | -0.5 |
| $C_{951}H_{1537}N_{213}O_{414}S_{13}$ | HexNAc(10)Hex(21)NeuAc(7) | 22981.21341 | 22995.24797 | +0.1 |
| $C_{953}H_{1539}N_{217}O_{409}S_{13}$ | HexNAc(14)Hex(16)NeuAc(7) | 22983.26678 | 22997.30129 | -2.7 |
| $C_{950}H_{1540}N_{208}O_{420}S_{13}$ | HexNAc(8)Hex(29)NeuAc(2) | 22998.19100 | 23012.22565 | -1.7 |
| $C_{953}H_{1538}N_{214}O_{415}S_{13}$ | HexNAc(9)Hex(19)NeuAc(9) | 23036.21922 | 23050.25379 | -1.1 |
| $C_{954}H_{1543}N_{213}O_{416}S_{13}$ | HexNAc(11)Hex(22)NeuAc(6) | 23055.25019 | 23069.28479 | 0.0 |
| $C_{956}H_{1545}N_{217}O_{411}S_{13}$ | HexNAc(15)Hex(17)NeuAc(6) | 23057.30356 | 23071.33811 | -2.3 |
| $C_{958}H_{1545}N_{221}O_{407}S_{13}$ | HexNAc(17)Hex(11)NeuAc(8) | 23073.33620 | 23087.37070 | -3.5 |
| $C_{956}H_{1541}N_{217}O_{413}S_{13}$ | HexNAc(11)Hex(15)NeuAc(10) | 23085.26209 | 23099.29664 | -0.1 |
| $C_{954}H_{1544}N_{210}O_{421}S_{13}$ | HexNAc(8)Hex(26)NeuAc(6) | 23094.22337 | 23108.25023 | -0.9 |
| $C_{957}H_{1549}N_{213}O_{418}S_{13}$ | HexNAc(12)Hex(23)NeuAc(5) | 23129.28697 | 23143.32161 | -1.0 |
| $C_{957}H_{1547}N_{213}O_{419}S_{13}$ | HexNAc(10)Hex(22)NeuAc(7) | 23143.26623 | 23157.30087 | 0.0 |
| $C_{963}H_{1552}N_{222}O_{410}S_{13}$ | HexNAc(17)Hex(10)NeuAc(9) | 23202.37879 | 23216.41334 | -2.2 |
| $C_{960}H_{1555}N_{213}O_{420}S_{13}$ | HexNAc(13)Hex(24)NeuAc(4) | 23203.32375 | 23217.35843 | +0.1 |
| $C_{960}H_{1553}N_{213}O_{421}S_{13}$ | HexNAc(11)Hex(23)NeuAc(6) | 23217.30301 | 23231.33770 | +1.8 |
| $C_{962}H_{1555}N_{217}O_{416}S_{13}$ | HexNAc(15)Hex(18)NeuAc(6) | 23219.35639 | 23233.39102 | -1.2 |
| $C_{963}H_{1555}N_{213}O_{421}S_{13}$ | HexNAc(8)Hex(18)NeuAc(9)Fuc(4) | 23255.31866 | 23269.35338 | -1.3 |
| $C_{964}H_{1563}N_{215}O_{419}S_{13}$ | HexNAc(17)Hex(23)NeuAc(2) | 23271.39758 | 23285.43228 | -2.3 |
| $C_{962}H_{1554}N_{214}O_{422}S_{13}$ | HexNAc(10)Hex(21)NeuAc(8) | 23272.30883 | 23286.34352 | +0.3 |
| $C_{964}H_{1556}N_{218}O_{417}S_{13}$ | HexNAc(14)Hex(16)NeuAc(8) | 23274.36220 | 23288.39684 | 0.0 |
| $C_{964}H_{1561}N_{215}O_{420}S_{13}$ | HexNAc(15)Hex(22)NeuAc(4) | 23285.37685 | 23299.41155 | +0.1 |
| $C_{963}H_{1559}N_{213}O_{423}S_{13}$ | HexNAc(12)Hex(24)NeuAc(5) | 23291.33979 | 23305.37452 | -2.0 |
| $C_{963}H_{1552}N_{216}O_{421}S_{13}$ | HexNAc(9)Hex(17)NeuAc(11) | 23294.30441 | 23308.33907 | +2.1 |
| $C_{965}H_{1560}N_{214}O_{424}S_{13}$ | HexNAc(11)Hex(22)NeuAc(7) | 23346.34561 | 23360.38034 | -0.2 |
| $C_{964}H_{1558}N_{212}O_{427}S_{13}$ | HexNAc(8)Hex(24)NeuAc(8) | 23352.30855 | 23366.34331 | -1.2 |
| $C_{965}H_{1561}N_{211}O_{429}S_{13}$ | HexNAc(8)Hex(26)NeuAc(7) | 23385.31878 | 23399.35357 | -1.2 |
| $C_{967}H_{1563}N_{215}O_{424}S_{13}$ | HexNAc(12)Hex(21)NeuAc(7) | 23387.37216 | 23401.40689 | +0.0 |
| $C_{967}H_{1559}N_{215}O_{426}S_{13}$ | HexNAc(8)Hex(19)NeuAc(11) | 23415.33068 | 23429.36542 | +2.6 |
| $C_{969}H_{1567}N_{213}O_{426}S_{13}$ | HexNAc(10)Hex(21)NeuAc(7)Fuc(3) | 23419.89714 | 23433.42194 | -0.2 |
| $C_{968}H_{1566}N_{214}O_{426}S_{13}$ | HexNAc(12)Hex(23)NeuAc(6) | 23420.38239 | 23434.41716 | -1.8 |
| $C_{969}H_{1564}N_{216}O_{425}S_{13}$ | HexNAc(11)Hex(19)NeuAc(9) | 23442.37797 | 23456.41272 | -1.1 |
| $C_{971}H_{1566}N_{220}O_{420}S_{13}$ | HexNAc(15)Hex(14)NeuAc(9) | 23444.43134 | 23458.46604 | -3.5 |
| $C_{971}H_{1571}N_{217}O_{423}S_{13}$ | HexNAc(16)Hex(20)NeuAc(5) | 23455.44599 | 23469.48074 | -0.2 |
| $C_{969}H_{1570}N_{210}O_{433}S_{13}$ | HexNAc(9)Hex(29)NeuAc(5) | 23492.36579 | 23506.40066 | +1.3 |
| $C_{971}H_{1570}N_{214}O_{428}S_{13}$ | HexNAc(11)Hex(22)NeuAc(7)Fuc(1) | 23492.40352 | 23506.43833 | -0.1 |
| $C_{972}H_{1573}N_{213}O_{429}S_{13}$ | HexNAc(11)Hex(23)NeuAc(6)Fuc(2) | 23509.41883 | 23523.45368 | +1.0 |
| $C_{973}H_{1570}N_{218}O_{425}S_{13}$ | HexNAc(13)Hex(17)NeuAc(9) | 23538.46583 | 23524.43107 | -0.5 |
| $C_{974}H_{1574}N_{214}O_{430}S_{13}$ | HexNAc(10)Hex(21)NeuAc(8)Fuc(2) | 23564.42464 | 23578.45950 | -1.3 |
| $C_{976}H_{1576}N_{218}O_{425}S_{13}$ | HexNAc(14)Hex(16)NeuAc(8)Fuc(2) | 23566.47802 | 23580.51282 | +0.2 |
| $C_{976}H_{1578}N_{218}O_{426}S_{13}$ | HexNAc(16)Hex(19)NeuAc(6) | 23584.48858 | 23598.52339 | -1.9 |
| $C_{975}H_{1574}N_{216}O_{430}S_{13}$ | HexNAc(11)Hex(20)NeuAc(9) | 23604.43079 | 23618.46562 | +0.7 |
| $C_{975}H_{1579}N_{213}O_{433}S_{13}$ | HexNAc(12)Hex(26)NeuAc(5) | 23615.44544 | 23629.48033 | +1.3 |
| $C_{976}H_{1577}N_{215}O_{432}S_{13}$ | HexNAc(11)Hex(22)NeuAc(8) | 23637.44102 | 23651.47588 | 0.0 |
| $C_{978}H_{1583}N_{213}O_{433}S_{13}$ | HexNAc(11)Hex(23)NeuAc(6)Fuc(3) | 23655.47674 | 23669.51167 | -2.4 |
| $C_{977}H_{1582}N_{214}O_{433}S_{13}$ | HexNAc(13)Hex(25)NeuAc(5) | 23656.47199 | 23670.50688 | +0.1 |
| $C_{978}H_{1580}N_{216}O_{432}S_{13}$ | HexNAc(12)Hex(21)NeuAc(8) | 23678.46757 | 23692.50244 | +0.7 |
| $C_{980}H_{1585}N_{217}O_{431}S_{13}$ | HexNAc(15)Hex(21)NeuAc(6) | 23705.51486 | 23719.54973 | +0.5 |
| $C_{980}H_{1584}N_{214}O_{434}S_{13}$ | HexNAc(10)Hex(21)NeuAc(8)Fuc(3) | 23710.48255 | 23724.51749 | -0.7 |
| $C_{979}H_{1583}N_{215}O_{434}S_{13}$ | HexNAc(12)Hex(23)NeuAc(7) | 23711.47780 | 23725.51270 | -0.7 |
| $C_{979}H_{1581}N_{215}O_{435}S_{13}$ | HexNAc(10)Hex(22)NeuAc(9) | 23725.45707 | 23739.49197 | +2.6 |
| $C_{982}H_{1583}N_{221}O_{428}S_{13}$ | HexNAc(15)Hex(14)NeuAc(10) | 23735.52676 | 23749.56158 | -0.1 |
| $C_{980}H_{1586}N_{214}O_{436}S_{13}$ | HexNAc(12)Hex(25)NeuAc(6) | 23744.48803 | 23758.52297 | +0.6 |
| $C_{984}H_{1586}N_{222}O_{428}S_{13}$ | HexNAc(16)Hex(13)NeuAc(10) | 23776.55331 | 23790.58814 | +1.6 |
| $C_{983}H_{1584}N_{220}O_{431}S_{13}$ | HexNAc(13)Hex(15)NeuAc(11) | 23782.51625 | 23796.55111 | -0.4 |
| $C_{982}H_{1587}N_{215}O_{436}S_{13}$ | HexNAc(11)Hex(22)NeuAc(8)Fuc(1) | 23783.49893 | 23797.53387 | 0.1 |
| $C_{985}H_{1586}N_{224}O_{426}S_{13}$ | HexNAc(17)Hex(10)NeuAc(11) | 23784.56963 | 23798.60443 | -4.0 |
| $C_{982}H_{1587}N_{215}O_{437}S_{13}$ | HexNAc(11)Hex(23)NeuAc(8) | 23799.49385 | 23813.52879 | +0.9 |
| $C_{984}H_{1593}N_{213}O_{437}S_{13}$ | HexNAc(11)Hex(23)NeuAc(6)Fuc(4) | 23801.53465 | 23815.56965 | -0.7 |
| $C_{985}H_{1592}N_{218}O_{434}S_{13}$ | HexNAc(15)Hex(20)NeuAc(7) | 23834.55745 | 23848.59237 | -1.2 |
| $C_{984}H_{1588}N_{216}O_{438}S_{13}$ | HexNAc(10)Hex(21)NeuAc(10) | 23854.49966 | 23868.53461 | +1.1 |
| $C_{986}H_{1590}N_{220}O_{433}S_{13}$ | HexNAc(14)Hex(16)NeuAc(10) | 23856.55303 | 23870.58793 | +1.1 |
| $C_{984}H_{1593}N_{213}O_{441}S_{13}$ | HexNAc(11)Hex(27)NeuAc(6) | 23865.51431 | 23879.54931 | +2.0 |
| $C_{987}H_{1595}N_{219}O_{434}S_{13}$ | HexNAc(16)Hex(19)NeuAc(7) | 23875.58400 | 23889.61893 | -1.2 |
| $C_{984}H_{1591}N_{213}O_{442}S_{13}$ | HexNAc(9)Hex(26)NeuAc(8) | 23879.49357 | 23893.52858 | -0.5 |
| $C_{986}H_{1591}N_{217}O_{438}S_{13}$ | HexNAc(11)Hex(20)NeuAc(10) | 23895.52621 | 23909.56116 | +1.3 |
| $C_{987}H_{1594}N_{216}O_{440}S_{13}$ | HexNAc(11)Hex(22)NeuAc(9) | 23928.53644 | 23942.57143 | +0.1 |
| $C_{990}H_{1603}N_{213}O_{441}S_{13}$ | HexNAc(11)Hex(23)NeuAc(6)Fuc(5) | 23947.59256 | 23961.62764 | +0.1 |
| $C_{991}H_{1602}N_{218}O_{439}S_{13}$ | HexNAc(15)Hex(21)NeuAc(7) | 23996.61027 | 24010.64528 | -3.3 |
| $C_{992}H_{1604}N_{214}O_{442}S_{13}$ | HexNAc(10)Hex(21)NeuAc(8)Fuc(5) | 24002.59837 | 24016.63346 | -2.4 |
| $C_{991}H_{1607}N_{215}O_{442}S_{13}$ | HexNAc(16)Hex(27)NeuAc(3) | 24007.62492 | 24021.65998 | -3.7 |
| $C_{993}H_{1602}N_{222}O_{435}S_{13}$ | HexNAc(17)Hex(15)NeuAc(9) | 24012.64291 | 24026.67786 | -1.2 |
| $C_{992}H_{1598}N_{220}O_{439}S_{13}$ | HexNAc(12)Hex(16)NeuAc(12) | 24032.58512 | 24046.62010 | +1.2 |
| $C_{991}H_{1603}N_{215}O_{444}S_{13}$ | HexNAc(12)Hex(25)NeuAc(7) | 24035.58345 | 24049.61851 | +2.5 |
| $C_{990}H_{1601}N_{213}O_{447}S_{13}$ | HexNAc(9)Hex(27)NeuAc(8) | 24041.54340 | 24055.58148 | +1.0 |
| $C_{994}H_{1605}N_{221}O_{437}S_{13}$ | HexNAc(17)Hex(17)NeuAc(8) | 24045.65314 | 24059.68813 | -1.2 |
| $C_{992}H_{1608}N_{214}O_{445}S_{13}$ | HexNAc(14)Hex(28)NeuAc(4) | 24054.61442 | 24068.64951 | -1.6 |
| $C_{991}H_{1604}N_{212}O_{449}S_{13}$ | HexNAc(9)Hex(29)NeuAc(7) | 24074.55663 | 24088.59174 | +0.7 |
| $C_{993}H_{1604}N_{216}O_{444}S_{13}$ | HexNAc(11)Hex(22)NeuAc(9)Fuc(1) | 24074.59435 | 24088.62941 | -0.4 |
| $C_{996}H_{1603}N_{225}O_{434}S_{13}$ | HexNAc(17)Hex(10)NeuAc(12) | 24075.66504 | 24089.69998 | -3.6 |
| $C_{997}H_{1613}N_{221}O_{438}S_{13}$ | HexNAc(20)Hex(19)NeuAc(5) | 24105.71066 | 24119.74568 | -3.0 |
| $C_{993}H_{1607}N_{213}O_{449}S_{13}$ | HexNAc(10)Hex(28)NeuAc(7) | 24115.58317 | 24129.61830 | +2.4 |
| $C_{996}H_{1610}N_{216}O_{447}S_{13}$ | HexNAc(12)Hex(24)NeuAc(8) | 24164.62604 | 24178.66115 | +0.3 |
| $C_{999}H_{1617}N_{219}O_{443}S_{13}$ | HexNAc(18)Hex(22)NeuAc(5) | 24185.71038 | 24199.74547 | -0.9 |
| $C_{1001}H_{1610}N_{226}O_{437}S_{13}$ | HexNAc(17)Hex(9)NeuAc(13) | 24204.70764 | 24218.74261 | -2.5 |
| $C_{998}H_{1611}N_{217}O_{448}S_{13}$ | HexNAc(11)Hex(22)NeuAc(10) | 24219.63186 | 24233.66697 | -0.8 |
| $C_{1000}H_{1613}N_{221}O_{443}S_{13}$ | HexNAc(15)Hex(17)NeuAc(10) | 24221.68523 | 24235.72030 | -2.7 |
| $C_{998}H_{1614}N_{214}O_{452}S_{13}$ | HexNAc(10)Hex(27)NeuAc(8) | 24244.62577 | 24258.66094 | 0.0 |
| $C_{1004}H_{1618}N_{226}O_{438}S_{13}$ | HexNAc(20)Hex(11)NeuAc(10) | 24264.76515 | 24278.80017 | -5.5 |
| $C_{1001}H_{1621}N_{217}O_{448}S_{13}$ | HexNAc(16)Hex(25)NeuAc(5) | 24265.71012 | 24279.74526 | -4.2 |
| $C_{1001}H_{1617}N_{217}O_{450}S_{13}$ | HexNAc(12)Hex(23)NeuAc(9) | 24293.66864 | 24307.70379 | -0.8 |
| $C_{1002}H_{1621}N_{213}O_{457}S_{13}$ | HexNAc(9)Hex(29)NeuAc(8) | 24365.65204 | 24379.68728 | -0.2 |
| $C_{1004}H_{1623}N_{217}O_{452}S_{13}$ | HexNAc(13)Hex(24)NeuAc(8) | 24367.70541 | 24381.74060 | -0.9 |
| $C_{1004}H_{1621}N_{217}O_{453}S_{13}$ | HexNAc(11)Hex(23)NeuAc(10) | 24381.68468 | 24395.71987 | -1.6 |
| $C_{1008}H_{1633}N_{213}O_{453}S_{13}$ | HexNAc(11)Hex(23)NeuAc(6)Fuc(8) | 24385.76628 | 24399.80160 | -1.6 |
| $C_{1008}H_{1624}N_{222}O_{449}S_{13}$ | HexNAc(14)Hex(16)NeuAc(12) | 24438.74387 | 24452.77901 | -1.3 |
| $C_{1013}H_{1632}N_{226}O_{446}S_{13}$ | HexNAc(19)Hex(12)NeuAc(11) | 24514.83402 | 24528.86915 | -4.3 |
| $C_{1015}H_{1642}N_{218}O_{455}S_{13}$ | HexNAc(15)Hex(21)NeuAc(7)Fuc(4) | 24580.84191 | 24594.87722 | -3.1 |
| $C_{1012}H_{1634}N_{218}O_{458}S_{13}$ | HexNAc(12)Hex(23)NeuAc(10) | 24584.76405 | 24598.79932 | +0.2 |
| $C_{1014}H_{1636}N_{222}O_{453}S_{13}$ | HexNAc(16)Hex(18)NeuAc(10) | 24586.81742 | 24600.85265 | -1.9 |
| $C_{1015}H_{1641}N_{221}O_{454}S_{13}$ | HexNAc(18)Hex(21)NeuAc(7) | 24605.84839 | 24619.88364 | -3.8 |
| $C_{1021}H_{1641}N_{227}O_{453}S_{13}$ | HexNAc(16)Hex(10)NeuAc(15) | 24745.87192 | 24760.90932 | -2.3 |
| $C_{1030}H_{1666}N_{218}O_{472}S_{13}$ | HexNAc(14)Hex(27)NeuAc(8) | 25056.94326 | 25071.98096 | -2.3 |